\documentclass[fp,twocolumn]{jpsj3}
\usepackage{txfonts}

\title{Ferroaxial order: Classification, symmetry, materials, and properties}

\author{Tsuyoshi Kimura$^1$\thanks{tkimura@ap.t.u-tokyo.ac.jp}}
\inst{$^1$Department of Applied Physics, University of Tokyo, Bunkyo-ku, Tokyo 113-8656, Japan} 

\abst{Ferroaxial order—characterized by the spontaneous alignment of a time-reversal- and space-inversion-invariant axial vector—has recently emerged as a distinct class of ferroic order in crystalline materials. This review offers a comprehensive overview of recent experimental and theoretical advances in ferroaxial research. Beginning with a historical background, the fundamental symmetry principles governing ferroaxial order are presented, and representative material families that undergo pure ferroaxial phase transitions are highlighted. The paper then surveys state-of-the-art experimental techniques for domain visualization and examines recent breakthroughs in nonvolatile domain control via external stimuli. Finally, emerging physical phenomena characteristic of ferroaxial order are discussed alongside microscopic mechanisms. By synthesizing these key developments, this review highlights the potential of ferroaxial materials for discovering novel physical properties and enabling functional applications.}

\kword{ferroic order, ferroaxial order, axial vector, symmetry, domains, electric toroidal dipole}

\begin{document}
\maketitle

\section{Introduction}

Ferroics are defined as materials possessing a spontaneous, switchable order parameter.\cite{Aizu1,Schmid1,Schmid2,Fiebig1} Ferroaxial order is characterized by a time-reversal-even axial vector and has attracted growing interest as a distinct class of ferroic order. Unlike conventional ferroics, such as ferromagnetic or ferroelectric systems, ferroaxial order breaks neither time-reversal nor space-inversion symmetry. Instead, it breaks mirror symmetries parallel to the principal axis and twofold rotational symmetries perpendicular to it. Notably, the mirror symmetry perpendicular to the principal axis remains intact, clearly distinguishing ferroaxiality from chirality which requires the complete absence of any mirror symmetry. As with other ferroic orders, ferroaxial order emerges via a phase transition from a non-ferroaxial parent state. Upon undergoing this ferroaxial transition, the crystal forms ferroaxial domains characterized by opposite signs of the order parameter. 

The history of research on ferroaxial order traces back to the 2011 study by Johnson {\it et al.}\cite{Johnson1} They interpreted the spin-driven ferroelectric polarization observed in the multiferroic Cu$_3$Nb$_2$O$_8$ in terms of the coupling between spin helicity and a macroscopic axial vector originating from structural rotation, introducing the term ``ferroaxial class'' for crystal classes that support a macroscopic axial vector. Although physical quantities represented by such axial vectors had already been discussed,\cite{Schmid1,Schmid2} the associated physical properties had not been observed at that time. In Ref. \citen{Johnson1}), the authors also pointed out that the spin-driven ferroelectricity in RbFe(MoO$_4$)$_2$ previously reported\cite{Kenzelmann1} could also be interpreted in the same manner. This study triggered subsequent investigations into several multiferroics belonging to the ferroaxial class, such as RbFe(MoO$_4$)$_2$,\cite{Hearmon1} CaMn$_7$O$_{12}$,\cite{Johnson2} and In$_2$NiMnO$_6$.\cite{Terada1} Although these early studies discussed the ferroaxial nature solely in terms of its role as the origin of spin-driven ferroelectricity, they motivated Hlinka {\it et al.} to view ferroaxiality as an independent ferroic order whose order parameter is a macroscopic structural distortion with an axial-vector symmetry.\cite{Hlinka1} Consequently, their symmetry-based classification of ferroaxial phase transitions provided a comprehensive guide for investigating the structure, domain phenomena, and tensor properties of ferroaxial order. Moreover, the conceptual position of ferroaxial order within the broader landscape of ferroic orders with vector order parameters—each associated with distinct symmetry breaking—has been discussed in Refs. \citen{Hlinka2,Cheong1}). In Ref. \citen{Cheong1}), Cheong coined the term ``ferro-rotational'', which is in effect a rephrasing of the original concept of ``ferroaxial''. (To avoid confusion, this review consistently uses the term ``ferroaxial'', which was coined first.) However, no substantial experimental studies focusing on ferroaxial order were conducted in the 2010s. 

In 2020, Jin {\it et al.} experimentally confirmed the presence of ferroaxial domains in RbFe(MoO$_4$)$_2$, a representative ferroaxial material, using rotational anisotropy second-harmonic generation.\cite{Jin1} In the same year, Hayashida {\it et al.} succeeded in visualizing the spatial distribution of ferroaxial domains in another ferroaxial material NiTiO$_3$ by employing optical methods based on the electrogyration effect as well as scanning transmission electron microscopy combined with convergent-beam electron diffraction.\cite{Hayashida1} These experimental observations of ferroaxial domain states served as a catalyst, drawing renewed attention to research on ferroaxial order as a new category of ferroic order in crystalline materials. Consequently, since the 2020s, a wide range of studies have been conducted focusing on materials development, the observation and manipulation of domain states, the proposal and demonstration of unique physical properties and functionalities, and a microscopic understanding on ferroaxial order.   

In the following sections, symmetry considerations and the order parameter associated with axial-vector symmetry, such as the electric toroidal moment, are first outlined. Next, ferroaxial materials studied to date are surveyed, including glaserite-type systems like RbFe(MoO$_4$)$_2$, ilmenite-type NiTiO$_3$, and the transition-metal dichalcogenide 1$T$-TaS$_2$. State-of-the-art experimental probes capable of detecting ferroaxial transitions and domain structures are then discussed, along with recent developments in domain switching driven by external stimuli. Finally, theoretical developments toward a microscopic understanding of ferroaxial order are introduced, followed by a discussion of open challenges and future directions for ferroaxial materials.

\section{Symmetry of ferroaxial order}

\subsection{Axial-vector symmetry}
The symmetry of ferroaxial order is characterized by that of an axial vector (or pseudovector). An axial vector is typically defined by the cross product of two polar vectors, and describes rotational effects or ``handedness'' rather than a straight-line direction. Here, we briefly explain the characteristics of axial vectors by comparing them with polar vectors. Polar vectors and axial vectors are two distinct categories of vectors in physics, classified by their behavior under spatial coordinate reversals. Figure 1 illustrates the effects of mirror and twofold rotation operations on a polar vector (left panels) and an axial vector (right panels). Under mirror operations, a polar vector reverses its sign when the mirror plane is perpendicular to the vector's direction ($m_{\perp}$, Fig. 1B), whereas it remains unchanged when the mirror plane is parallel to it ($m_{\parallel}$, Fig. 1A). By contrast, the sign of an axial vector remains unchanged under the $m_{\perp}$ operation (Fig. 1F), but reverses under the $m_{\parallel}$ operation (Fig. 1E). In the case of a twofold rotation operation, both vectors behave identically: their signs reverse when the rotation axis is perpendicular to the vectors ($2_{\perp}$, Figs. 1D and 1H), but remain unchanged when it is parallel to them ($2_{\parallel}$, Figs. 1C and 1G). Consequently, the symmetry requirement for an axial vector is the simultaneous breaking of $m_{\parallel}$ and $2_{\perp}$ symmetries. 

\begin{figure}[b]
\begin{center}
\includegraphics[width=0.4\textwidth]{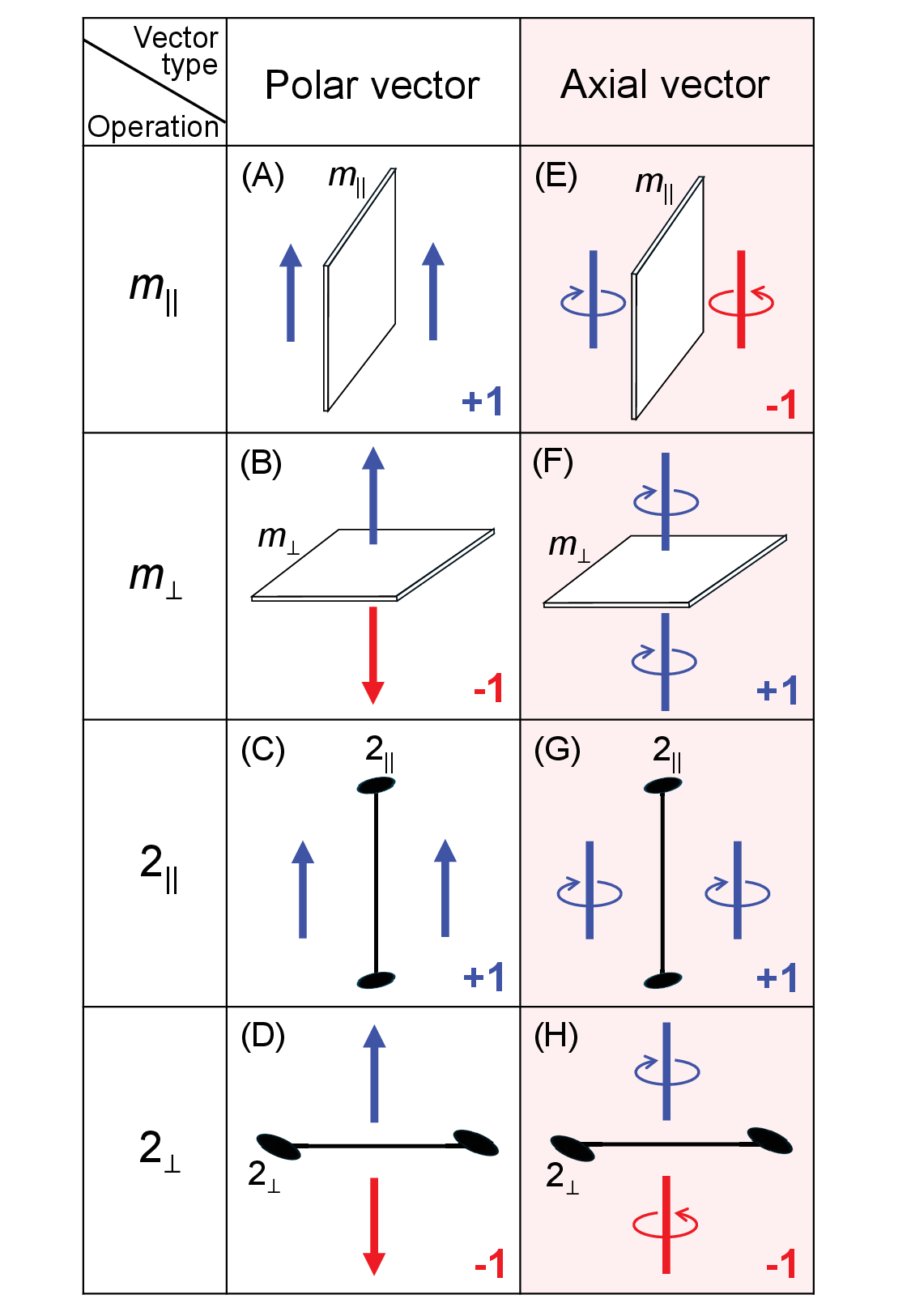}
\end{center}
\caption{Transformations of a polar vector (A-D) and an axial vector (E-H) under symmetry operations: a mirror plane parallel to the vector, $m_{\parallel}$ (A,E), a mirror plane perpendicular to the vector, $m_{\perp}$ (B,F), a twofold rotation axis parallel to the vector, $2_{\parallel}$ (C,G), and a twofold rotation axis perpendicular to the vector, $2_{\perp}$ (D,H). ``+1 (-1)'' in each panel indicates whether the vector retains (reverses) its sign under each operation.}
\label{f1}
\end{figure}

Representative examples of polar vector are electric dipole moment {\bf p} and electric polarization {\bf P} which is the uniform alignment of {\bf p} and corresponds to the order parameter for ferroelectric order (Fig. 2A). Examples of axial vector often cited in contrast to these polar vectors are magnetic dipole moments {\it m} and its uniform arrangement, magnetization {\it M}, which corresponds to the order parameter for ferromagnetic order (Fig. 2D). However, these magnetic axial vectors exhibit an additional symmetry breaking, namely, time-reversal symmetry breaking. An example of an axial vector that does not break time-reversal symmetry is a head-to-tail arrangement of electric dipole moments, termed ``electric toroidal dipole moment'', as illustrated in Fig. 2B.\cite{Dubovik1,Dubovik2} Recently, the uniform alignment of the electric toroidal dipole moment has been discussed as the order parameter for ferroaxial order,\cite{Hlinka2,Hayami1} and is defined as ${\bf A} \propto \sum_{i} {\bf r}_{i} \times {\bf p}_{i}$ where ri denotes a position vector of {\bf p}$_{\it i}$ at {\it  i} site from a symmetrical center. On the other hand, an example of a time-reversal-broken polar vector is the magnetic toroidal dipole moment—a head-to-tail arrangement of magnetic dipole moments—whose uniform alignment, ${\bf T} \propto \sum_{i} {\bf r}_{i} \times {\bf m}_{i}$, corresponds to the order parameter for ferrotoroidal order, a state that breaks both time-reversal and space-inversion symmetries (Fig. 2C).\cite{Schmid1,Spaldin1} Overall, Fig. 2 classifies the four types of ferroic orders whose order parameters are first-rank tensors (i.e., vectors) based on whether they are polar or axial and time-reversal even or odd. 

\begin{figure}
\begin{center}
\includegraphics[width=0.45\textwidth]{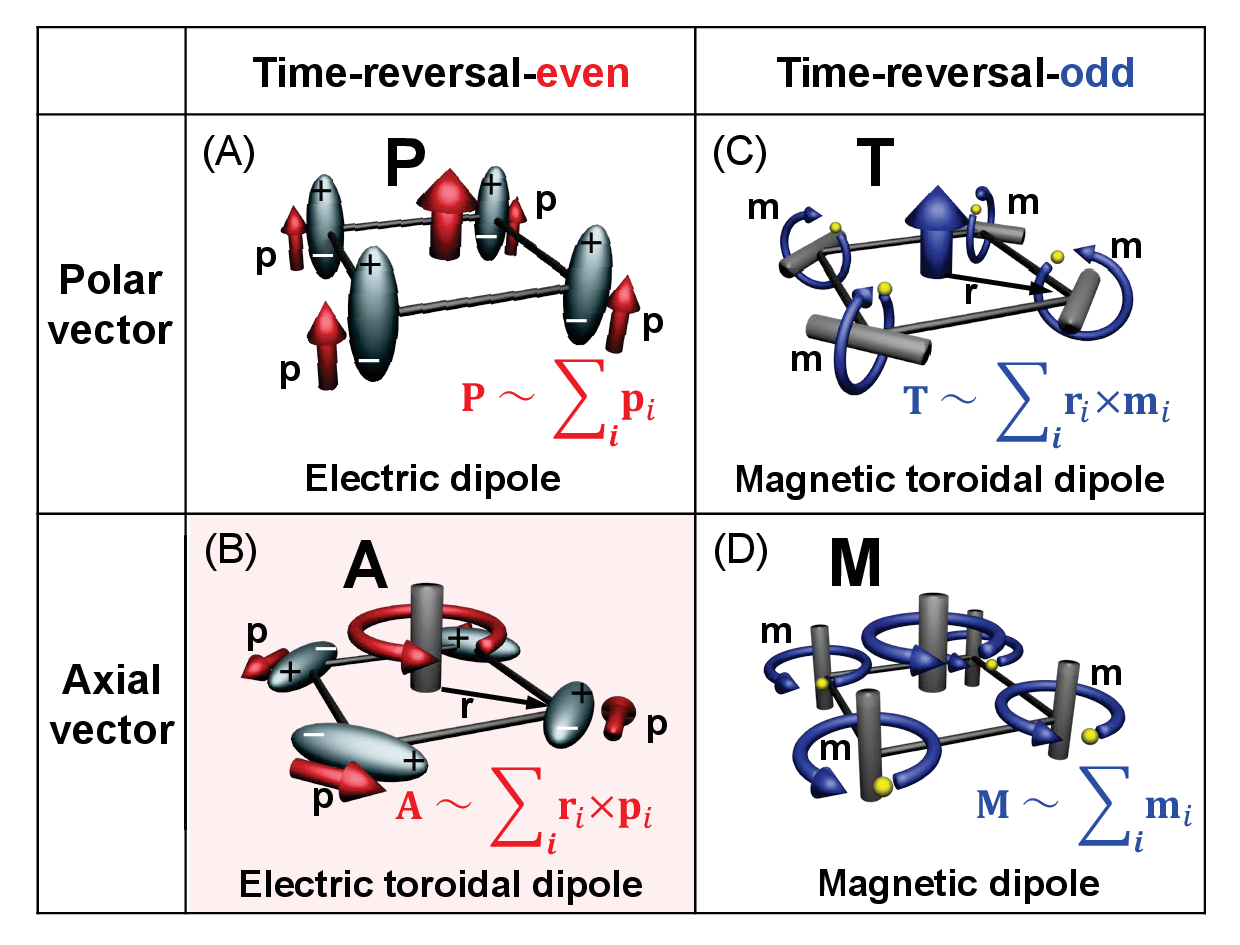}
\end{center}
\caption{Examples of polar and axial vectors classified by time-reversal symmetry. Time-reversal-even polar (A) and axial (B) vectors formed by uniform and vortex arrangements, respectively, of electric dipoles. Time-reversal-odd polar (C) and axial (D) vectors formed by vortex and uniform arrangements, respectively, of magnetic dipoles. Here, {\bf p} and {\bf m} denote local electric and magnetic dipoles, respectively, located at position vector {\bf r}. Inspired by Refs. \citen{Fiebig1,Cheong1,Jin1}).}
\label{f2}
\end{figure}

\begin{figure*}[t]
\begin{center}
\includegraphics[width=0.9\textwidth]{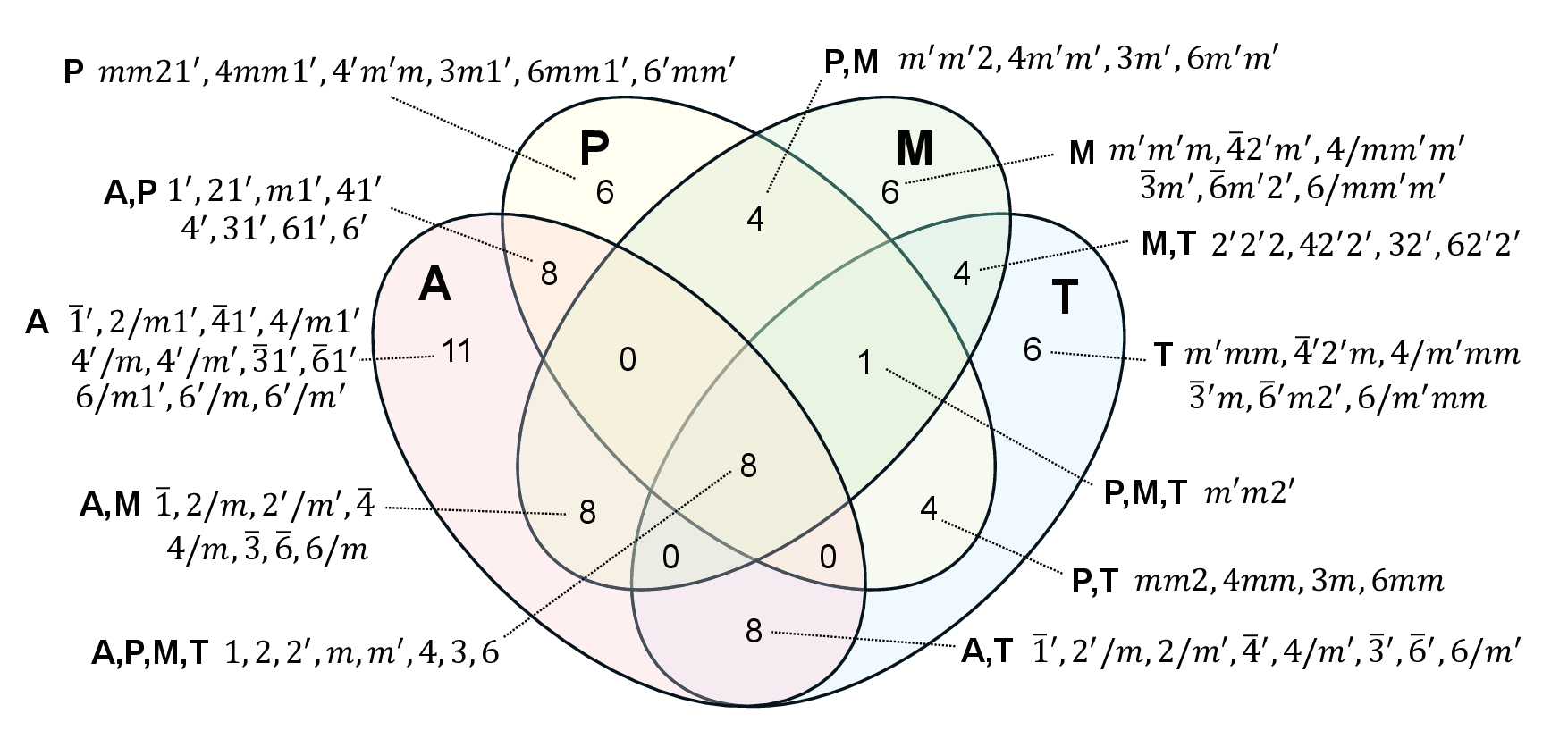}
\end{center}
\caption{Venn diagram illustrating the relationships among ferroaxial ({\bf A}), ferroelectric ({\bf P}), ferromagnetic ({\bf M}), and ferrotoroidic ({\bf T}) magnetic point groups. Numbers in each sector indicate the group count. Inspired by Refs. \citen{Schmid2,Hayami1,Hayami2,Yang1}).}
\label{f3}
\end{figure*}

\subsection{Ferroaxial point groups}
The symmetry of ferroaxial order in crystalline materials is characterized by that of time-reversal-even axial vector, that is, the simultaneous breaking of $m_{\parallel}$ and $2_{\perp}$ symmetries. Among the 32 crystallographic point groups, the following 13 satisfy this requirement:\cite{Hlinka1} 
\begin{center}
$1, \bar{1}, 2, m, 2/m, 3, \bar{3}, 4, \bar{4}, 4/m, 6, \bar{6}, {\rm and}\ 6/m$.
\end{center}
Thus, crystalline materials belonging to these point groups are classified as ferroaxial materials (or, more strictly, pyroaxial materials, in analogy with pyroelectric materials). While  $m_{\parallel}$ symmetry is forbidden,  $m_{\perp}$ symmetry is allowed. Consequently, five of these ferroaxial point groups are chiral ($1$, $2$, $3$, $4$, and $6$), whereas eight are achiral ($\bar{1}$, $m$, $2/m$, $\bar{3}$ , $\bar{4}$, $4/m$, $\bar{6}$, and $6/m$). Furthermore, six of them are pyroelectric (i.e., polar: $1$, $2$, $m$, $3$, $4$, and $6$), and five are centrosymmetric ($\bar{1}$, $2/m$, $\bar{3}$, $4/m$, and $6/m$).

In crystallography, the Aizu species (or ferroic species) classification scheme is used to describe ferroic phase transitions—processes in which a crystal transforms from a high-symmetry prototype phase into a low-symmetry phase hosting domains with distinct orientations or signs of the order parameter. Among the 212 nonmagnetic species,\cite{Aizu1,Aizu2} 124 are ferroaxial species.\cite{Hlinka1} Furthermore, 62 of these species are also fully ferroelectric and 61 are fully ferroelastic, in which electrical and mechanical control of ferroaxial domains, are expected, respectively. By contrast, eight are "pure" ferroaxial species that are accompanied by neither ferroelectric, ferroelastic, nor gyrotropic transitions ($\bar{4}2mF\bar{4}$, $4/mmmF4/m$, $4/mmmF\bar{4}$, $\bar{3}mF\bar{3}$, $\bar{6}2mF\bar{6}$, $6/mmmF6/m$, $6/mmmF\bar{6}$, and $6/mmmF\bar{3}$).\cite{Hlinka1,Konak1} In these pure ferroaxial species, only a pair of ferroaxial domains with opposite signs of the order parameter {\bf A} is formed, and no domain switching is expected by conjugate fields of other types of ferroic order. Nevertheless, a material exhibiting a pure ferroaxial transition serves as an ideal platform for investigating the intrinsic nature of ferroaxial order. 

The classification of ferroaxial point groups can be extended to magnetic point groups, where time-reversal is included as a symmetry operation.\cite{Hayami1,Hayami2,Yang1} Of the 122 magnetic point groups, 43 satisfy the requirements for axial vector symmetry, which corresponds to the simultaneous breaking of $m_{\parallel}$ and $2_{\perp}$ symmetries. Figure 3 presents a Venn diagram listing ferroaxial ({\bf A}) magnetic point groups along with other ferroic groups whose order parameters are first-rank tensors: ferroelectric ({\bf P}), ferromagnetic ({\bf M}), and ferrotoroidic ({\bf T}) groups. The numbers represent the count of groups in each sector. Eleven of the 122 magnetic point groups ($\bar{1}'$, $2/m1'$, $\bar{4}1'$, $4/m1'$, $4'/m$, $4'/m'$, $\bar{3}1'$, $\bar{6}1'$, $6/m1'$, $6'/m$, and $6'/m'$) are ferroaxial without spontaneous {\bf P}, {\bf M}, and {\bf T}, whereas eight groups ($1$, $2$, $2'$, $m$, $m'$, $4$, $3$, and $6$) host all four types of ferroic order parameters simultaneously.

\section{Ferroaxial materials}
Figure 4 presents schematic crystal structures of three representative ferroaxial compounds undergoing pure ferroaxial transitions: (a) RbFe(MoO$_4$)$_2$, (b) NiTiO$_3$, and (c) 1$T$-TaS$_2$. Each compound exhibits a pure ferroaxial transition from a high-symmetry non-ferroaxial phase (point group $\bar{3}m$) to a low-symmetry ferroaxial phase (point group $\bar{3}$) at its respective transition temperature. However, the driving mechanism of the ferroaxial transition—which breaks $m_{\parallel}$ and $2_{\perp}$ symmetries—differs among these compounds. 

\begin{figure*}[t]
\begin{center}
\includegraphics[width=1.0\textwidth]{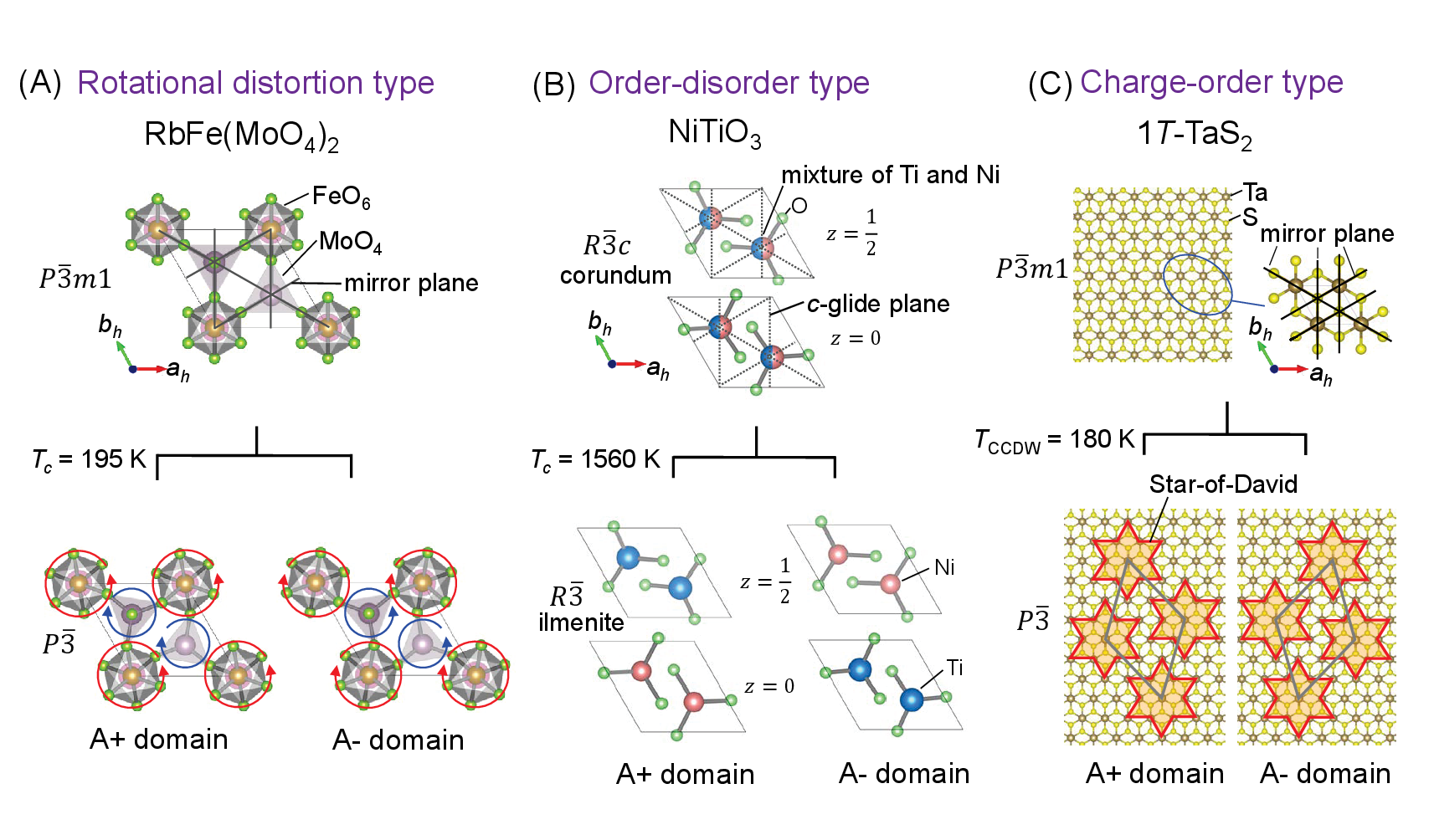}
\end{center}
\caption{Classification of ferroaxial materials in terms of the type of phase transition. Schematics of high-temperature non-ferroaxial structures (upper panels) and low-temperature ferroaxial structures (lower panels) of (A) rotational distortion type RbFe(MoO$_4$)$_2$, (B) order-disorder type NiTiO$_3$, and (C) charge-order type 1$T$-TaS$_2$.}
\label{f4}
\end{figure*}

\subsection{Rotational distortion type}
Figure 4A shows the temperature evolution of a structural phase transition in RbFe(MoO$_4$)$_2$. At room temperature, the crystal structure belongs to the non-ferroaxial space group $P\bar{3}m1$. Upon cooling, it undergoes a transition into a ferroaxial phase (space group $P\bar{3}$) at $T_c \approx 190$ K.\cite{Waskowska1} RbFe(MoO$_4$)$_2$ belongs to the glaserite-type compound family, $X_{(\square;1)}$$Y_{(\square;2)}$[$M$($T$O$_4$)$_2$], where $\square$ denotes a vacancy.\cite{Nikolova1} In RbFe(MoO$_4$)$_2$, $X$ = Rb, $M$ = Fe, and $T$ = Mo. The glaserite-type structure is characterized by an alternating corner-sharing arrangement of $M$O$_6$ octahedra and $T$O$_4$ tetrahedra (upper panel of Fig. 4A). This arrangement enables the rotation of $T$O$_4$ and $M$O$_6$ about the hexagonal $c$ axis, where the rotation of $T$O$_4$ induces an out-of-phase rotation in the neighboring $M$O$_6$ (blue and red curved arrows in the lower panel of Fig. 4A). Although the local axial vectors {\bf a} of $T$O$_4$ and $M$O$_6$ are antiparallel, the magnitude of {\bf a}$_{T{\rm O_4}}$  differs from that of {\bf a}$_{M{\rm O_6}}$. Consequently, the net axial vector {\bf A} remains finite in the manner of ``ferri'' order.\cite{Nagai1} Thus, the ferroaxial transition in RbFe(MoO$_4$)$_2$ is of the rotational distortion type, in which rotational distortions break both $m_{\parallel}$ and $2_{\perp}$ symmetries. Depending on the rotation sense—either clockwise or counterclockwise—two possible domain states with opposite signs of {\bf A} are formed. A ferroaxial transition driven by such a rotational distortion also develops in some other glaserite-type compounds such as K$_2$Zr(PO$_4$)$_2$ ($\bar{3}mF\bar{3}$),\cite{Yamagishi1,Kajita1,Yang2} Na-superionic conductors such as NaSn$_2$(PO$_4$)$_3$ ($\bar{3}mF\bar{3}$),\cite{Rodrigo1} and ordered double perovskite-type compounds such as Sr$_2$CuWO$_6$ ($4/mmmF4/m$).\cite{Gateshki1,Manoun1} 

\subsection{Order-disorder type}
Figure 4B displays the ferroaxial transition in NiTiO$_3$, which is categorized as an order-disorder type. At temperatures above $T_c \approx 1,560$ K, NiTiO$_3$ adopts the corundum structure with the non-ferroaxial space group $R\bar{3}c$, in which Ni$^{2+}$ and Ti$^{4+}$ cations are randomly distributed over the cation sites (upper panel of Fig. 4B).\cite{Boysen1} Upon cooling, cation ordering of Ni$^{2+}$ and Ti$^{4+}$ takes place at $T_c$, which breaks the $c$-glide plane and results in a structural phase transition into a ferroaxial phase with the space group of $R\bar{3}$ (lower panel of Fig. 4B). The ferroaxial phase adopts the ilmenite structure in which two domain states with opposite signs of A are formed depending on the stacking sequence of cation layers (Ni-Ti-Ni-Ti or Ti-Ni-Ti-Ni). Therefore, the ferroaxial transition in NiTiO$_3$, corresponding to a transition from the disordered corundum structure to the ordered ilmenite structure, is classified as an order-disorder type. In the ferroaxial ilmenite structure, other divalent-metal ions can replace Ni$^{2+}$ ions (e.g., MnTiO$_3$, FeTiO$_3$, and CoTiO$_3$). In these ilmenite compounds, however, the ferroaxial transition, i.e., order-disorder transition, has not been observed because their expected $T_c$ lies well above their melting (or decomposition) temperatures. Nevertheless, $T_c$ can be lowered through chemical substitution in FeTiO$_3$, enabling the realization of this ferroaxial transition. Indeed, the FeTiO$_3$-Fe$_2$O$_3$ solid solution series exhibits an order-disorder type ferroaxial transition similar to that of NiTiO$_3$, with its $T_c$ strongly depending on the ratio of FeTiO$_3$ to Fe$_2$O$_{3}$.\cite{Lawson1} As another example of order-disorder type ferroaxial materials, martyite, Zn$_3$(V$_2$O$_7$)(OH)$_2$·2H$_2$O, was recently reported to exhibit an order-disorder type ferroaxial transition at $T_c = 200$ K ($P\bar{3}m1 \rightarrow P\bar{3}$), driven by the formation of hydrogen-bonded toroidal H$_2$O hexamers.\cite{Nomura1} 

\subsection{Charge-order type}
The van der Waals layered dichalcogenide 1$T$-TaS$_2$ is a well-known charge-density-wave (CDW) system in which 13 Ta atoms cluster into a Star-of-David motif.\cite{Fazekas1} 
The upper panel of Fig. 4C presents the high-symmetry phase above 550 K (non-ferroaxial space group: $P\bar{3}m1$). 
Upon cooling from the high-symmetry phase, 1$T$-TaS$_2$ undergoes successive CDW transitions, entering an incommensurate phase (ICCDW) at 550 K, a nearly-commensurate phase (NCCDW) at 350 K, and a commensurate phase (CCDW) at 180 K.\cite{Wilson1} 
The CCDW phase is formed by the close packing of these Star-of-David clusters (lower panel of Fig. 4C), whereas the NCCDW phase consists of hexagonal patches of such distortions with a uniform axial vector, separated by diffuse discommensurations. The ICCDW phase retains $m_{\parallel}$ symmetry. In contrast, both the NCCDW and CCDW phases break $m_{\parallel}$ symmetry and lower the space group to ferroaxial $P\bar{3}$, thereby giving rise to a pair of ferroaxial domains with opposite signs of {\bf A}. Consequently, the ferroaxial order in 1$T$-TaS$_2$ is driven by the CDW—that is, by charge ordering. 

\begin{table*}[t]
\caption{List of ferroaxial compounds undergoing a ferroaxial phase transition. The list is restricted to compounds with trigonal, tetragonal, or hexagonal structures in their low-symmetry ferroaxial phases. RD, OD, and CO denote rotational distortion, order-disorder, and charge order, respectively.}
\label{t1}
\begin{center}
\includegraphics[width=0.9\textwidth]{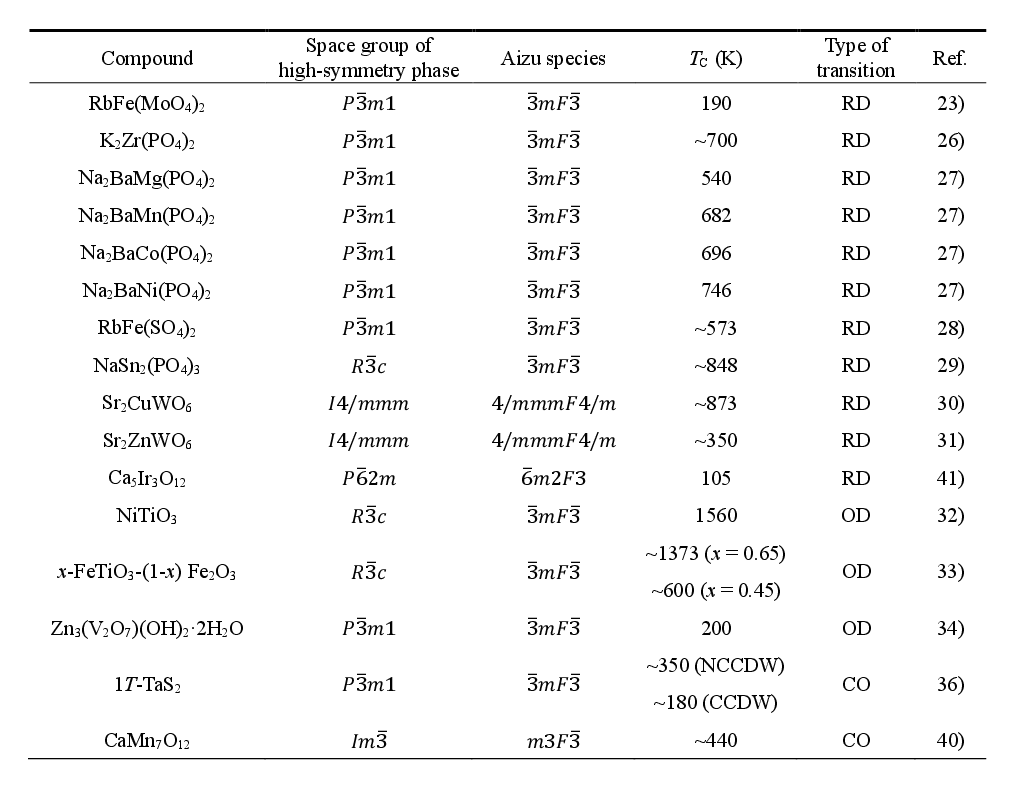}
\end{center}
\end{table*}

Other examples of charge-order type ferroaxial materials are rare-earth tritellurides, $R$Te$_3$ ($R$ = rare earth), which crystallizes in an orthorhombic structure (point group: $mmm$) in the high-symmetry phase. Upon cooling, $R$Te$_3$ undergoes a phase transition into a CDW phase with the point group $2/m$.\cite{Yumigeta1,Singh1} This phase transition corresponds to one of ferroaxial species accompanied by a ferroelastic transition.\cite{Hlinka1} The density wave in $R$Te$_3$, termed “ferroaxial density wave”, emerges as a CDW driven by orbital textures that break mirror and rotational symmetries, and has been discussed in the context of an axial Higgs mode.\cite{Singh1,Wulferding1} Another example of charge-order type ferroaxial materials is CaMn$_7$O$_{12}$. This compound exhibits a ferroaxial transition from the non-ferroaxial $Im\bar{3}$ phase to the ferroaxial $R\bar{3}$ phase at about 440 K, which is attributed to the Mn$^{3+}/$Mn$^{4+}$ charge ordering.\cite{Bochu1}

Table 1 summarizes ferroaxial materials that undergo a ferroaxial phase transition alongside their high-symmetry space groups, Aizu species, ferroaxial transition temperatures, and transition types. This table is not limited to materials showing pure ferroaxial transitions, but excludes the materials showing transitions into monoclinic and triclinic ferroaxial phases.

\section{Domain observation and control}
One of the defining characteristics of ferroic materials breaking a certain symmetry is the formation of domain states and their nonvolatile control by an external stimulus such as a conjugate field. Prior to the 2010s, physical phenomena to identify the sign of the ferroaxial order parameter A or ferroaxial domain states were far less established than those for ferromagnetic and ferroelectric order, such as magneto-optical effects and electric-dipole-active optical second-harmonic generation (SHG), respectively. This is partly because ferroaxial order breaks neither time-reversal nor space-inversion symmetry. However, following experimental demonstrations of ferroaxial domain states by rotational anisotropy SHG\cite{Jin1} and electrogyration\cite{Hayashida1} in 2020, various new observation methods have emerged. These advances in domain observation have spurred attempts to control ferroaxial domains, recently culminating in demonstrations of domain switching using electric fields\cite{Liu1} and terahertz light.\cite{Zeng1} In this section, recent developments in the observation and control of ferroaxial domain states are reviewed. 

\subsection{Domain observation} 
Methods for probing the ferroaxial order parameter {\bf A} and visualizing its spatial distribution—namely, ferroaxial domains—can be broadly categorized into diffraction techniques, linear optical effects (e.g., linear electrogyration), nonlinear optical effects (e.g., SHG), and other physical or chemical phenomena. 

{\it Diffraction.} Scanning microdiffraction is an effective technique for spatially resolving ferroaxial domains: A+ and A- domains, which are related by $m_{\parallel}$ or $2_{\perp}$ symmetry operations of the parent high-symmetry phase. Because these operations are broken in the ferroaxial phase, A+ and A- domains are crystallographically nonequivalent under the point group of the ferroaxial phase. Consequently, these two domains can be distinguished using diffraction methods by examining appropriate Bragg reflections. In the $R\bar{3}$  ilmenite structure such as NiTiO$_3$, the calculated reflection intensity ($\propto |F|^2$, where $F$ is the crystal structure factor) at $hkil = 11\bar{2}\underline{3n}$ strongly depends on the domain states. 
For example, $|F_{11 \bar{2} \underline{15}}|$ $(|F_{\bar{1} \bar{1}2\underline{15}}|)$ for the A+ domain is one order of magnitude larger (smaller) than that for the A- domain. Therefore, by mapping the $11\bar{2}\underline{15}$ or $\bar{1}\bar{1}2\underline{15}$ reflection, the spatial distributions of the ferroaxial domains can be imaged. Figures 5A and 5B show the two-dimensional intensity maps on the $11\bar{2}\underline{15}$ and $\bar{1}\bar{1}2\underline{15}$ reflections, respectively, obtained by scanning x-ray diffraction (XRD) measurements for a NiTiO$_3$ crystal shown in Fig. 5C.\cite{Hayashida2} In these maps, both high-intensity (red) and low-intensity (blue) regions are visible, with reversed contrast between the two maps. Given the difference in F between A+ and A- domains, the observed contrast directly reflects the ferroaxial domain distribution. 

Electron diffraction-based microscopy is also applicable to imaging ferroaxial domains. In fact, dark-field transmission electron microscopy reported in 1989 visualized submicron-scale twin domains—which, from a modern perspective, are nothing other than ferroaxial domains—in ilmenite–hematite solid solutions (FeTiO$_3$-Fe$_2$O$_3$) exhibiting the ferroaxial phase transition $R\bar{3}c \rightarrow R\bar{3}$.\cite{Nord1} Recently, ferroaxial domain states in NiTiO$_3$ have been visualized by combining scanning transmission electron microscopy with convergent-beam electron diffraction, achieving sensitivity to picometer-scale atomic displacements at a nanometer-scale spatial resolution.\cite{Hayashida1} Submicron-scale stripe domain structures, predominantly separated by {001} domain walls, were also visualized in RbFe(MoO$_4$)$_2$ using cryogenic transmission electron microscopy.\cite{Gil1}

\begin{figure}
\begin{center}
\includegraphics[width=0.5\textwidth]{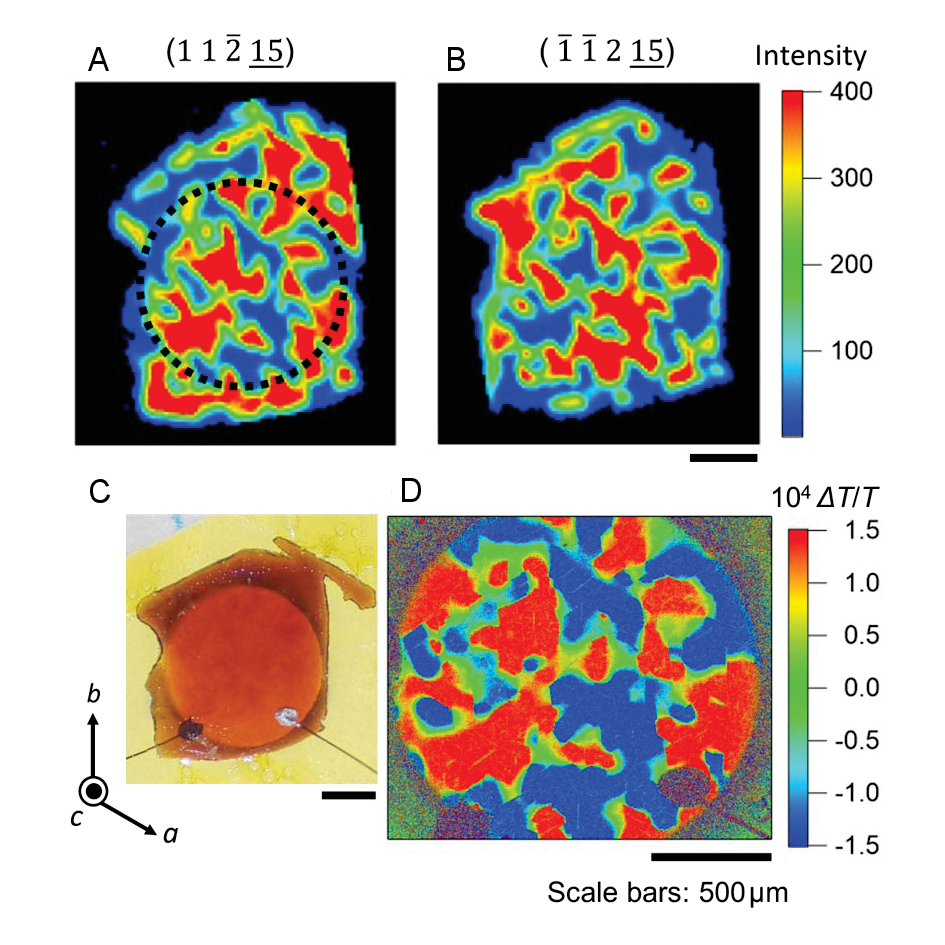}
\end{center}
\caption{Ferroaxial domains observed in NiTiO$_3$ by x-ray diffraction (XRD) and electrogyration measurements. (A,B) Two-dimensional XRD intensity maps of the reflections (A) $11\bar{2}\underline{15}$ and (B) $\bar{1}\bar{1}2\underline{15}$. The color contrasts in (A) and (B) are inverted relative to each other. (C) Photograph of the sample. (D) Two-dimensional electrogyration map. The dashed circle in panel (A) corresponds to the observation region of panel (D). Scale bars: 500 $\mu$m. The red and blue regions in panels (A) and (D) show good spatial agreement and correspond to either A+ or A- domains. Reprinted with permission from Ref. \citen{Hayashida2}). Copyright 2021 American Physical Society.}
\label{f5}
\end{figure}

{\it Electrogyration.} Linear electrogyration—a phenomenon in which optical rotation is linearly induced by an electric field—is an effective method for probing the ferroaxial order parameter {\bf A} and spatially resolving ferroaxial domains with micrometer-scale resolution.\cite{Hayashida1} In centrosymmetric ferroaxial point groups ($\bar{1}, 2/m, \bar{3}, 4/m, {\rm and}\ 6/m$), natural optical rotation is forbidden. However, applying an electric field $E$ along their principal axis (or along any axes for $\bar{1}$) breaks inversion and mirror symmetries, rendering them chiral and gyrotropically active via the electrogyration effect. Electrogyration is described by the change in the gyration tensor $g_{ij}$ as a function of $E$ and expressed as a power series,
\begin{equation}
g_{ij}=g_{ij}^{(0)}+\gamma_{ijk}E_k+\beta_{ijkl}E_{k}E_{l}+\cdots.
\end{equation}
Here, $g_{ij}^{(0)}$ represents the natural optical activity, while $\gamma_{ijk}$ and $\beta_{ijkl}$ represent the linear and quadratic electrogyration coefficients, respectively. Thus, linear electrogyration is characterized by the third-rank axial tensor $\gamma_{ijk}$. In centrosymmetric ferroaxial point groups, both the Pockels effect and the inverse piezoelectric effect are symmetry-forbidden, making linear electrogyration the sole optical effect directly proportional to the applied $E$. The sign of the tensor component $\gamma_{333}$, which describes the configuration where light propagation $k$ and $E$ are both parallel to {\bf A} ({\bf k} $\parallel$ {\bf E} $\parallel$ {\bf A}), depends on the sign of {\bf A}. Consequently, the direction of the electric-field-induced optical rotation in the A+ domain is opposite to that in the A- domain, enabling ferroaxial domains to be distinguished by using linear electrogyration. 

Figure 5D shows the spatial distribution of the relative difference in transmitted light intensity between positive and negative electric fields ($\Delta T/T$) for the NiTiO$_3$ crystal evaluated in the XRD mapping shown in Figs. 5A and 5B.\cite{Hayashida2} The measurement was carried out in the {\bf k} $\parallel$ {\bf E} $\parallel$ {\bf A} configuration. The $\Delta T/T$ value corresponds to linear electrogyration when the angle between the polarizer and analyzer is set to $\pm 45^{\circ}$. In the $\Delta T/T$ map, the observed contrast matches the XRD mapping well (compare Fig. 5D with the region enclosed by the dotted line in Fig. 5A). This consistency between the domain structures identified by the two complementary methods demonstrates their effectiveness in mapping ferroaxial domains. Furthermore, while the XRD mapping probes domain structures near the surface, electrogyration mapping reveals the domain distribution averaged along the thickness direction. This difference suggests that the ferroaxial domains in this crystal are nearly uniform (single domain) along the thickness direction ($\parallel c$ axis). Apart from NiTiO$_3$, ferroaxial domains have been reported in various ferroaxial materials such as RbFe(MoO$_4$)$_2$,\cite{Hayashida2} K$_2$Zr(PO$_4$)$_2$,\cite{Yamagishi1} and Na$_2$Ba$M$(PO$_4$)$_2$ ($M$ = Mn, Co, and Ni).\cite{Kajita2} 

{\it Second-harmonic generation (SHG).} SHG describes a process in which two photons from an incident light field interact simultaneously within a material, leading to the emission of a frequency-doubled light wave. Due to its sensitivity to symmetry breaking of either spatial or time-reversal operation, it has been widely used to observe the phase transition and visualize the domain structure in ferroelectrics.\cite{Fiebig2} Typically, the electric-dipole (ED) contribution is dominant in SHG, which is described by the equation $P_{i}^{\rm ED} (2\omega) \propto \chi_{ijkl}^{\rm ED} E_j (\omega) E_k (\omega)$ with $E$ being the incident light field at frequency $\omega$ and $P$ as nonlinear polarization that leaves the material as light wave at $2\omega$. Since the third-rank polar tensor $\chi_{ijkl}^{\rm ED}$ vanishes in systems with inversion symmetry, the ED SHG serves as a sensitive probe for ferroelectrics. However, SHG is allowed even in centrosymmetric systems if higher-order multipole contributions such as magnetic-dipole (MD) or electric-quadrupole (EQ) contributions are involved. Additionally, such SHG is enhanced near an optical resonance. 

For ferroaxial order, Jin {\it et al.} demonstrated the presence of domain states in RbFe(MoO$_4$)$_2$ using rotational anisotropy SHG ascribed to the EQ contribution described by $P_i^{\rm EQ} (2\omega) \propto \chi_{ijkl}^{\rm EQ} E_j (\omega) \partial_k E_l (\omega)$.\cite{Jin1} The EQ SHG is characterized by the fourth-rank polar tensor $\chi_{ijkl}^{\rm EQ}$ and is symmetry-allowed in all systems, even though its intensity is much weaker than that of ED SHG. Therefore, it represents the lowest-rank nonzero nonlinear optical process in centrosymmetric systems and can be observed in both the high-symmetry $\bar{3}m$ and low-symmetry ferroaxial $\bar{3}$ phases of RbFe(MoO$_4$)$_2$. However, the breaking of $m_\parallel$ symmetry at the ferroaxial transition rotates the anisotropic SHG patterns, thereby allowing rotational anisotropy SHG measurements to probe the ferroaxial transition. Furthermore, the direction of the rotation in the ferroaxial $\bar{3}$ phase depends on the sign of {\bf A}, which can be used to distinguish ferroaxial domain states. Apart from RbFe(MoO$_4$)$_2$, this technique has been applied to probe ferroaxial domain states in other ferroaxial materials, such as 1$T$-TaS$_2$.\cite{Luo1} Moreover, ferroaxial domains in NiTiO$_3$ have been visualized via scanning EQ SHG microscopy, revealing the unconventional nonpolar nature in the domain walls.\cite{Guo1} 

Circular intensity difference in SHG signals (CID-SHG) also provides an effective tool for investigating ferroaxial order and its domain states via higher-order multipole transitions, such as MD [$M_i^{\rm MD} (2\omega) \propto \chi_{ijk}^{\rm MD} E_j (\omega) E_k (\omega)$ where $M_i^{\rm MD} (2\omega)$ is nonlinear magnetization] and EQ transitions. This approach was first applied to the ferroaxial $\bar{3}$ phase of NiTiO$_3$, where both MD and EQ contributions yield identical functional forms for SHG.\cite{Yokota1} When fundamental light near the absorption edge propagates along the $c$ axis ($z$ direction), the resonant MD-SHG exhibits complex susceptibility tensors ($\chi = \chi' + i\chi ''$). In this case, the SHG intensity under circularly polarized light is given by: 
\begin{equation}
I \propto (|\chi^{(1)}|^2+|\chi^{(2)}|^2)(E_+^4+E_-^4)+2(\chi^{(2)''}\chi^{(1)'}-\chi^{(2)'}\chi^{(1)''})(E_+^4-E_-^4)
\end{equation}
where $E_\pm$ represent the two components of circular polarization, $\chi^{(1)} = \chi_{xxx} =-\chi_{xyy} =-\chi_{yxy} =-\chi_{yyx}$, and $\chi^{(2)}  = \chi_{yyy} =-\chi_{xxy} =-\chi_{xyx} =-\chi_{yxx}$. The second term in Eq. (2) depends on the circular polarization of the fundamental light, indicating that the SHG intensity generated by right-handed circularly polarized (RCP) light differs from that generated by left-handed circularly polarized (LCP) light. Furthermore, the $m_{\parallel}$ operation reverses the sign of $\chi^{(2)}$ while leaving $\chi^{(1)}$ unchanged. Consequently, the second term has opposite signs in the A+ and A- domains, enabling the identification of ferroaxial domain states via CID-SHG. Conceptual illustrations of CID-SHG arising from ferroaxial domains are shown in Figs. 6A and 6B. Based on this CID-SHG effect, spatially resolved measurements using circularly polarized SHG microscopy successfully revealed the ferroaxial domain structures in NiTiO$_3$.\cite{Yokota1} Figures 6C and 6D show the two-dimensional SHG images obtained by RCP and LCP fundamental light, respectively, at the same region. The color contrast is reversed between the image of Fig. 6C and Fig. 6D, where the bright and dark regions correspond to a pair of ferroaxial domains with opposite signs of {\bf A}. Furthermore, comparing these CID-SHG images with an electrogyration image of the same region (Fig. 6E) confirms that the bright and dark regions in CID-SHG images correspond to distinct ferroaxial domain (A+ and A-) states. Thus, CID-SHG provides an effective approach for visualizing ferroaxial domain structures. 

\begin{figure}
\begin{center}
\includegraphics[width=0.5\textwidth]{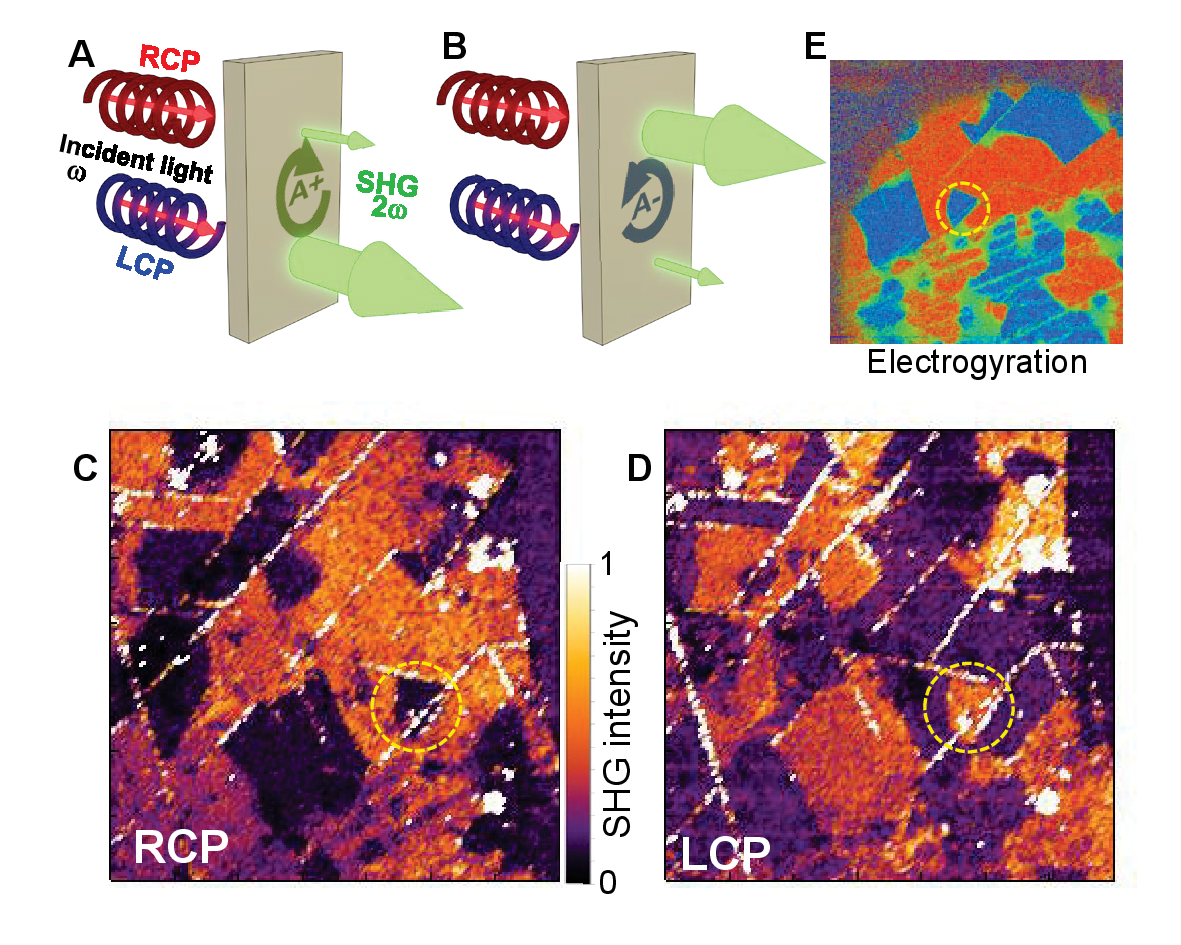}
\end{center}
\caption{ (A,B) Conceptual drawings of circular intensity difference in second-harmonic generation (CID-SHG) from A+ and A- domain states. The SHG intensity from a ferroaxial material depends on both the circular polarization of fundamental light and the sign of the ferroaxial order parameter {\bf A}. (C,D) Two-dimensional maps of CID-SHG intensities in NiTiO$_3$ obtained with (C) RCP and (D) LCP incident light. The color contrasts between (C) and (D) are inverted relative to each other. Line-shaped bright regions correspond to the interfaces between NiTiO$_3$ and TiO$_2$ impurity. The yellow dashed circle in each panel denotes the same domain. (E) Two-dimensional electrogyration map of ferroaxial domains of the same sample. The red and blue regions correspond to either A+ or A- domains. The yellow dashed circle in panel (E) corresponds to the CID-SHG observation region of panels (C) and (D). Adapted from Ref. \citen{Yokota1}).}
\label{f6}
\end{figure}

{\it Raman scattering.} In nonmagnetic materials, Raman optical activity (ROA)—defined as the difference in Raman intensities for circularly polarized incident and scattered light—has traditionally been considered to occur only in systems lacking inversion symmetry. Recently, however, ROA that depends on ferroaxial domains has been observed in centrosymmetric ferroaxial $\bar{3}$ phases, such as the (N)CCDW phases of 1$T$-TaS$_2$\cite{Lacinska1,Yang3} and the ilmenite phase of NiTiO$_3$.\cite{Kusuno1} Yang {\it et al.} attributed the origin of ROA in the ferroaxial phase to phonon modes with complex Raman tensors arising from optical absorption.\cite{Yang3} Considering the breaking of $m_{\parallel}$ symmetry in the ferroaxial phase, off-diagonal components $c$ in its Raman tensor ${\rm \bf R} = \left(\begin{smallmatrix} a & c \\ c & b \end{smallmatrix}\right)$ become nonzero. This is because the $m_{\parallel}$ operation on {\bf R}, corresponding to transformation into an opposite ferroaxial domain, yields ${\rm \bf R'} = \left(\begin{smallmatrix} a & -c \\ -c & b \end{smallmatrix}\right)$, and the nonzero off-diagonal components c ensure that ${\bf R'}$ is distinguishable from {\bf R}. When the tensor elements are complex, the Raman intensities exhibit a contrast in the counter-rotating circular polarization configurations. Consequently, a pair of ferroaxial domains can be identified by this reversed contrast.

Kusuno {\it et al.} reported a remarkable ROA in ferroaxial NiTiO$_3$ using circularly polarized Raman spectroscopy.\cite{Kusuno1} They observed intensity differences in the Stokes and anti-Stokes spectra alongside their domain dependence, demonstrating that centrosymmetric NiTiO$_3$ exhibits ROA induced by ferroaxial order. Furthermore, spatial mapping of ROA obtained by scanning the laser beam across the sample directly visualized ferroaxial domains. Their analysis—combining first-principles phonon calculations with tight-binding modeling—revealed that this effect arises from intrinsic electron-phonon coupling within the ED approximation, even in centrosymmetric, achiral, and nonmagnetic materials. Furthermore, they systematically carried out a symmetry analysis of ROA based on magnetic point groups.\cite{Watanabe1} Overall, these studies establish circularly polarized Raman spectroscopy as a powerful probe for investigating ferroaxial order and domains in centrosymmetric ferroaxial systems. Also, ROA has been reported in 4Hb-TaS$_2$ exhibiting ferroaxial CDW order, which reveals an interplay between phonons and charge order amplitude fluctuations with a distinct symmetry character, termed resonant chiral dressing.\cite{Barantani1} 

{\it Circular motion of polishing.} A selective polishing technique can also reveal ferroaxial domains. Ferroaxial domains in ilmenite NiTiO$_3$ and Fe$_{1.3}$Ti$_{0.7}$O$_3$ were visualized by leveraging extrinsic rotational motion during surface processing, such as macroscopic mechanical polishing, ion milling with specimen rotation, and crystal fracturing via twisting.\cite{Du1,Feng1} The circular motion of polishing couples with ferroaxial order, causing a difference in the surface removal rate between opposing domains and generating a height difference between them. Reversing the rotational direction of the polishing motion switches the relative removal rate between these opposite ferroaxial domains. This height difference can be captured using a circular differential interference contrast microscope, enabling the visualization of ferroaxial domains via surface topography changes.

\subsection{Domain control}
The manipulation of ferroic domain states using external stimuli is of technological importance, as these states are widely used for information storage as well as electric, magnetic, and optical switching. In the case of ferroaxial order, its order parameter ${\bf A} \propto \sum_{i} {\bf r}_{i} \times {\bf p}_{i}$ is represented by the cross product of two polar vectors, meaning its conjugate field must take the form of a cross product of two vector fields. Consequently, in pure ferroaxial materials lacking ferroelectric or ferroelastic order, domains do not linearly couple to stress or a static electric field alone, which restricts the ability to pole and switch ferroaxial domains. Although symmetry considerations suggest that a combination of an electric field and stress should effectively manipulate ferroaxial domain states,\cite{Hlinka1} the nature of the conjugate field required to switch these states had been neither thoroughly discussed nor experimentally demonstrated until the observation techniques for ferroaxial domains, introduced in the previous section, were developed in recent years. 

{\it Proposal for stress-induced switching.} As described above, the ferroaxial order parameter does not couple linearly with stress. However, by considering higher-order coupling, ferroaxial domains can, in principle, be switched. Such domain control was discussed within the framework of ``ferrobielasticity'' more than three decades ago, before the concept of ferroaxial order was proposed.\cite{Newnham1} Ferrobielasticity is a secondary ferroic phenomenon in which domain states differ in their elastic compliance tensors without displaying spontaneous strain. Mechanical stress induces strain that depends on the compliance of each domain. Beyond the coercive stress, the material minimizes its energy by switching domains toward the orientation with higher compliance along the stress direction, producing a characteristic stress-strain hysteresis loop. There are five pure ferrobielastic species ($6/mmmF\bar{3}m$, $6/mmmF\bar{3}$, $6/mF\bar{3}$, $\bar{3}mF\bar{3}$, and $4/mmmF4/m$). Three of these also belong to pure ferroaxial species ($4/mmmF4/m$, $\bar{3}mF\bar{3}$, and $6/mmmF\bar{3}$), implying that stress-induced domain switching via quadratic coupling is expected in materials exhibiting these phase transitions. Reference \citen{Newnham1}) considered a hypothetical $ABX_4$ compound with the point group $4/m$, in which domain states were expected to be switched by simultaneously applying a compressive stress $\sigma_{yy}$ and a shear stress $\sigma_{xy}$ to the sample (Fig. 7). Although their proposal focused on the domain switching of ferrobielastic order, the point group $4/m$ is inherently ferroaxial. Despite this early theoretical proposal, no experimental demonstration using this scheme has yet been reported. 

\begin{figure}
\begin{center}
\includegraphics[width=0.5\textwidth]{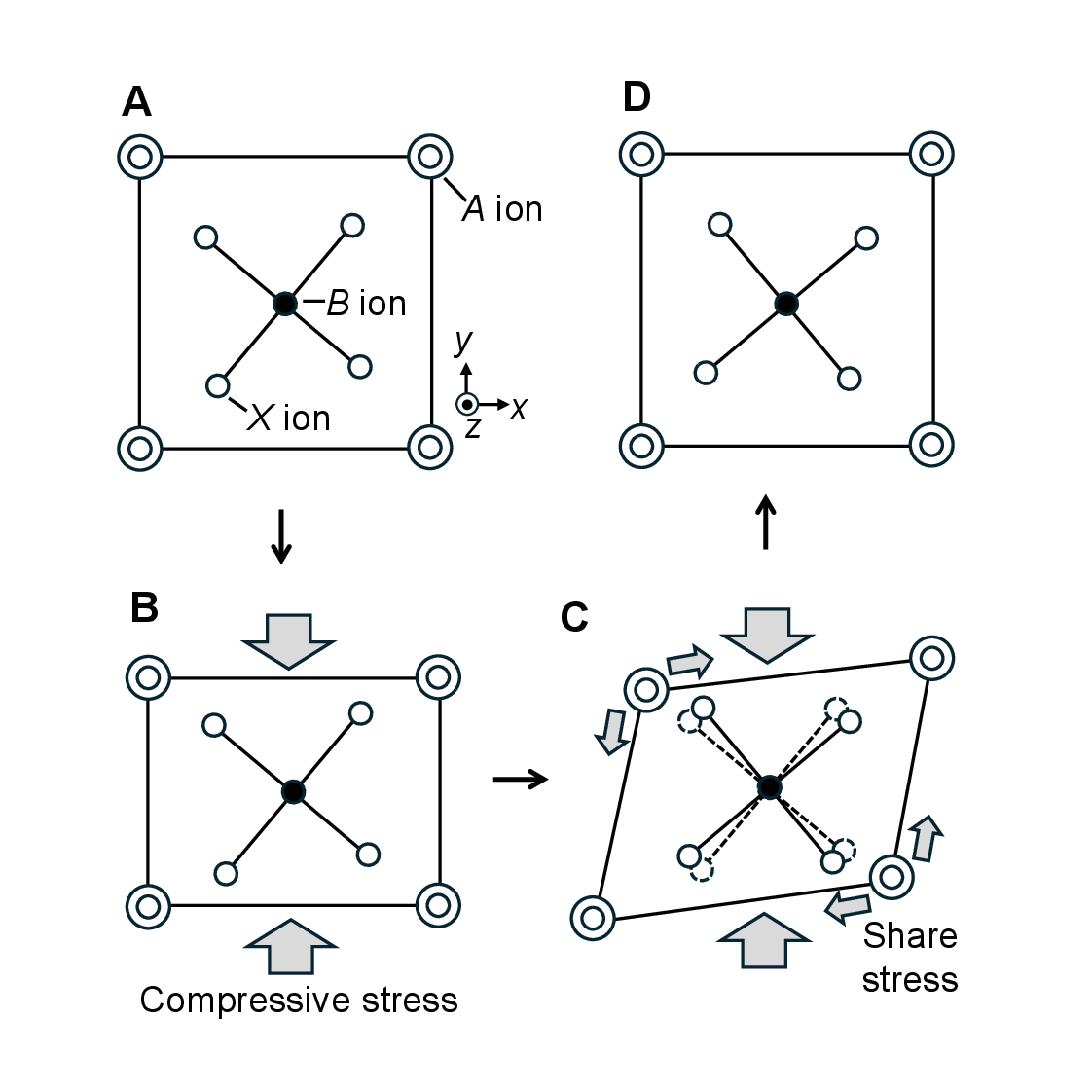}
\end{center}
\caption{Schematic of stress-induced domain switching proposed by Newnham and Cross.\cite{Newnham1} Panels A and D show two domain states of a hypothetical $ABX_4$ compound with the ferrobielastic (and ferroaxial) point group $4/m$. The $BX_4$ unit is oriented counterclockwise in (A) and clockwise (D). To switch from (A) to (D), compressive stress (B) is applied along the $y$ axis, producing a strain upon which shear stress about the $z$ axis can act (C). The combination of these two stresses brings $A$ ions into close proximity with $X$ ions, causing the $BX_4$ unit to rotate into the clockwise state (D).}
\label{f7}
\end{figure}

{\it Electrical switching.} As noted above, ferroaxial domains cannot, in principle, be controlled by applying a static electric field alone. Nevertheless, Liu {\it et al.} demonstrated hysteretic electric-field-induced switching of ferroaxial domain states in the ferroaxial NCCDW phase of nanometer-thick 1$T$-TaS$_2$ flakes in a two-probe device configuration, using ROA to visualize the domain evolution.\cite{Liu1} Following electric-field cooling from the non-ferroaxial ICCDW phase into the ferroaxial NCCDW phase, ROA mapping unambiguously revealed deterministic domain switching and domain wall formation in the vicinity of the electrodes. Furthermore, once domain walls were introduced between the two electrodes, isothermal switching was achieved within the NCCDW phase. Although such electric-field-induced switching is unexpected from symmetry considerations, Liu {\it et al.} proposed a mechanism based on first-principles calculations: the electric field drives domain wall motion by acting on local charge dipoles induced by CDW distortion at the domain wall, thereby switching the domain states.\cite{Liu1} Nevertheless, further investigations are required to fully elucidate the microscopic mechanism underlying this electric-field-induced ferroaxial domain switching. 

{\it Photo-induced switching.} In 2024, He {\it et al.} proposed a method for selectively poling and switching ferroaxial domains using light, wherein circularly polarized light pulses resonant with infrared-active phonons exert helicity-dependent control over domain states.\cite{He1} Utilizing two dynamical vector fields: an electric field of light {\bf E}$^{\omega}$ and the normal coordinate ${\rm {\bf Q}_{IR}}$ of an infrared-active phonon resonantly driven by {\bf E}$^{\omega}$, they constructed a ferroaxial conjugate field proportional to ({\bf E}$^{\omega} \times {\rm {\bf Q}_{IR}}$). This time-reversal-even axial vector directly couples to ferroaxial order parameter. In the case of linearly polarized light, which excites atomic motions parallel to {\bf E}$^{\omega}$, the term ({\bf E}$^{\omega} \times {\rm {\bf Q}_{IR}}$) vanishes, preventing coupling to the ferroaxial order. By contrast, circularly polarized light induces circular atomic motions when resonantly exciting a pair of degenerate phonon modes. In this dynamical regime, both {\bf E}$^{\omega}$ and ${\rm {\bf Q}_{IR}}$ rotate continuously, maintaining a directionally fixed cross product ({\bf E}$^{\omega} \times {\rm {\bf Q}_{IR}}$). Upon resonant circularly polarized light excitation, electrons and ions undergo circular motions: electrons track {\bf E}$^{\omega}$, whereas ions lag behind. This relative motion creates two orthogonal circulating dipoles that generate an effective axial conjugate field. This mechanism provides an experimentally accessible conjugate field for ferroaxial order, with its direction determined by the light helicity. 

\begin{figure}[b]
\begin{center}
\includegraphics[width=0.5\textwidth]{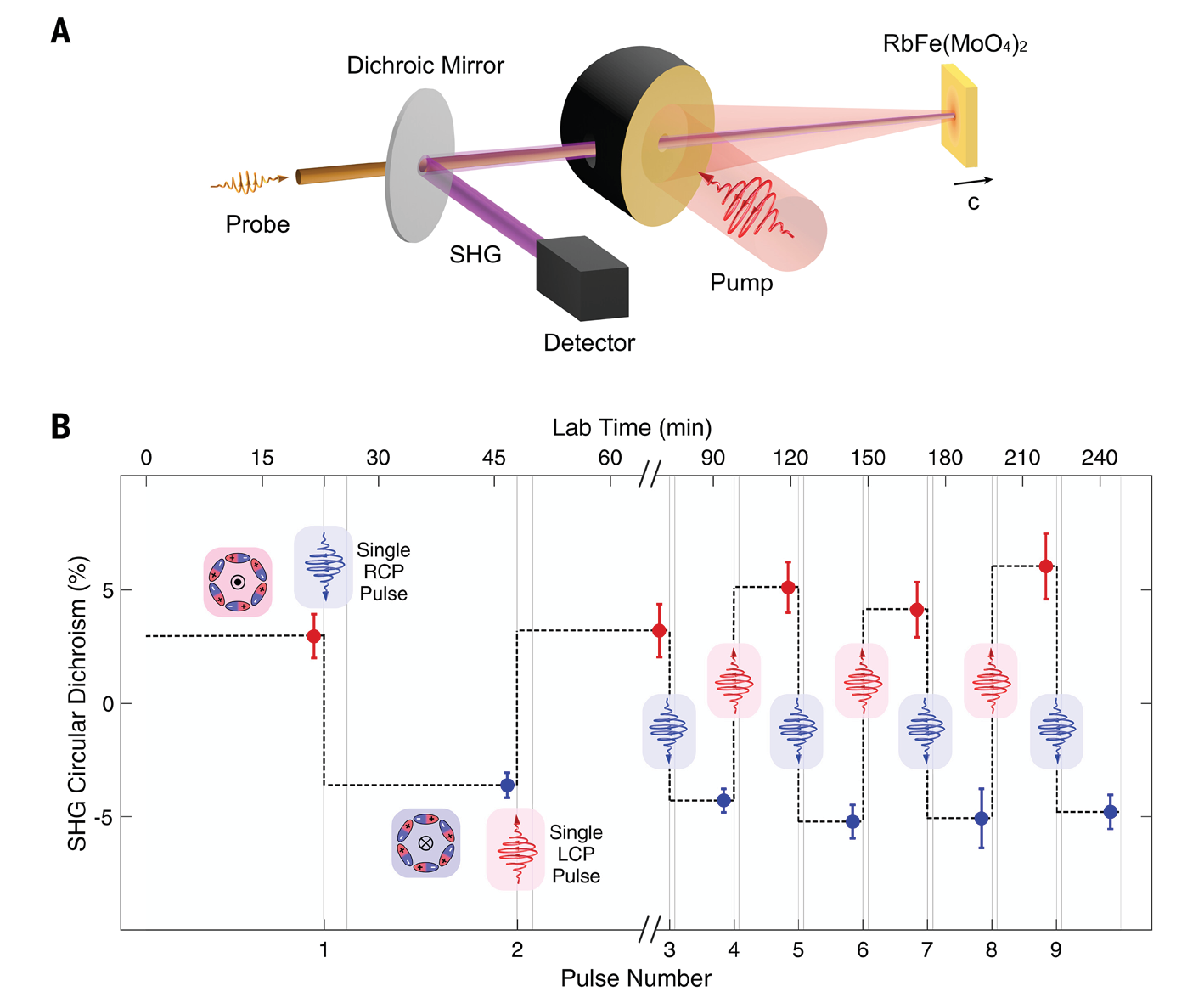}
\end{center}
\caption{(A) Schematic of the experimental setup for photo-induced switching of ferroaxial order. A circularly polarized terahertz excitation pulse drives circular motion of the doubly degenerate Eu symmetry phonons in RbFe(MoO$_4$)$_2$. The ferroaxial domain state at the photo-excited position is probed by CID-SHG signals. (B) Experimental demonstration of ferroaxial domain switching at a lattice temperature of 180 K induced by single terahertz excitation pulses. Reprinted with permission from Ref. \citen{Zeng1}). Copyright 2025 AAAS.}
\label{f8}
\end{figure}

In 2025, Zeng {\it et al.} experimentally demonstrated the direct, controlled manipulation of ferroaxial order, validating the theoretical proposal of the axial conjugate field.\cite{Zeng1} Specifically, they achieved photo-induced switching of ferroaxial order and domains by engineering an effective axial field generated by circularly driven terahertz phonon modes. Their experimental setup is shown in Fig. 8A. By exciting the doubly degenerate $E_u$ symmetry phonon at 24 THz in RbFe(MoO$_4$)$_2$ near $T_c$ using resonant, circularly polarized terahertz pulses, they probed the resulting ferroaxial state via CID-SHG imaging. The electric field of the terahertz pulse was tuned to resonate with the atomic vibration frequency. At temperatures above $T_c$, the light induced a transient ferroaxial order with a lifetime of only $\sim$$10^{-12}$ sec. In contrast, below $T_c$, a single pulse above a threshold fluence deterministically switched the ferroaxial domains into a stable state (Fig. 8B). Reversing the light's circular polarization successfully restored the domains to their original state. These results demonstrate that ferroaxial degrees of freedom can be optically manipulated via phonon excitation in a robust and reversible manner. The realization of photo-induced switching using an axial conjugate field establishes ferroaxial order as a primary ferroic order whose domain states can be controlled by its conjugate field. 

\section{Symmetry-dependent properties and functionalities}
As shown in Section 2, ferroaxial order breaks both mirror symmetries parallel to the principal axis and twofold rotational symmetries perpendicular to it. These broken symmetries give rise to unconventional physical phenomena and intriguing functionalities. This section introduces several key properties that exemplify these effects. 

\subsection{Transverse responses} 
Generally, the application of external fields induces conjugate physical quantities in the field direction (longitudinal responses). In ferroaxial materials, however, finite transverse responses—where external fields induce conjugate physical quantities along the direction perpendicular to both the field and the ferroaxial moment {\bf A}—are allowed alongside longitudinal responses due to broken $m_{\parallel}$ symmetry.\cite{Hayami1,Cheong2} For example, when an electric field {\bf E} (or a magnetic field {\bf B}) is applied perpendicular to {\bf A}, the induced electric polarization {\bf P} (or magnetization {\bf M}) tilts from the field direction toward the direction perpendicular to both {\bf E} ({\bf B}) and {\bf A}. Furthermore, this tilt direction is expected to be opposite between A+ and A- domains. Among such transverse responses, several intriguing properties have been proposed based on symmetry and model analyses. Example phenomena include longitudinal spin current by an external electric field,\cite{Hayami1,Roy1} antisymmetric thermopolarization where {\bf P} emerge perpendicular to an applied thermal gradient,\cite{Nasu1} nonlinear transverse magnetic susceptibility,\cite{Inda1} unconventional Hall effect characterized by the off-diagonal antisymmetric part of the linear conductivity tensor proportional to {\bf B},\cite{Hayami3} second-order nonlinear magnetostriction where the strain is induced by a second-order {\bf B},\cite{Kirikoshi1} and off-diagonal piezoresistivity, that is, linear change in off-diagonal components of resistivity under strain.\cite{Day-Roberts1} 

Experimental demonstrations of transverse responses in ferroaxial materials are challenging because signals ascribed to transverse responses are likely to be overlapped by those originating from longitudinal responses due to experimental uncertainty. To eliminate this uncertainty and obtain reliable data, antisymmetrisation using signals obtained in A+ and A- domain states is desired. An experimental attempt to detect a transverse response in the ferrimagnetic and ferroaxial compound Fe$_{1.23}$Ti$_{0.77}$O$_3$ has been reported recently by Du {\it et al.}\cite{Du2} Based on their experimental results of magnetic-force mapping using magnetic force microscopy combined with the domain observation via other techniques introduced in Section 4.1, they concluded to detect the transverse magnetic susceptibility of ferroaxial domains.

\subsection{Electric-field-induced chirality} 
\begin{figure}[b]
\begin{center}
\includegraphics[width=0.5\textwidth]{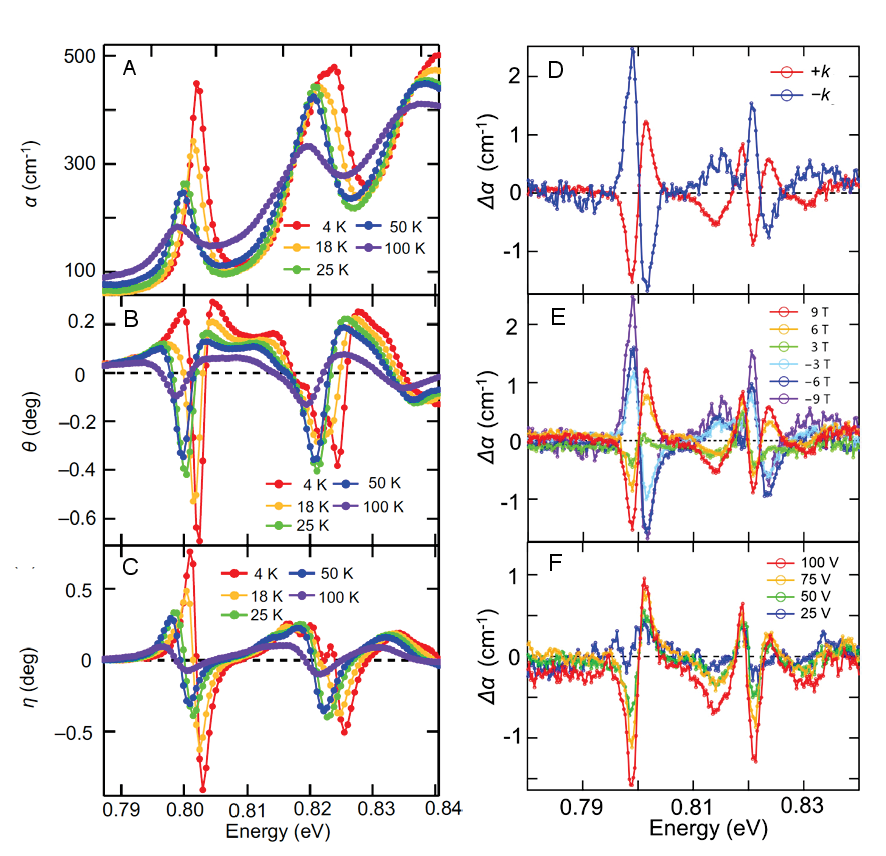}
\end{center}
\caption{Spectra of optical absorption, electrogyration, and electric-field-induced magnetochiral dichroism (E-MChD) in the ${\bf E} \parallel {\bf k} \parallel {\bf A}$ configuration for NiTiO$_3$ in the near-infrared region. (A-C) Spectra of absorption coefficient $\alpha$ (A), electric-field-induced optical rotation $\theta$ (B), and electric-field-induced ellipticity $\eta$ (C) under an applied voltage $V$ of 100 V. (D-F) Effect of light propagation direction ({\bf k}), magnetic field ({\bf B}), and electric field ({\bf E}) on E-MChD at 23 K. (D) Spectra of E-MChD obtained for $\pm k$. Here, $\Delta \alpha$ corresponds to the magnitude of E-MChD at $V$ = 100 V and $B$ = 9 T. (E) $B$ dependence of E-MChD spectra at $V$ = 100 V. (F) $V$ dependence of the E-MChD spectra at $B$ = 9 T. Adapted from Refs. \citen{Hayashida3,Hayashida4}).}
\label{f9}
\end{figure}

Chirality is characterized by broken mirror symmetry; thus, a pair of domain states in chiral materials is related by a mirror operation. Chirality can manifest in various physical phenomena. Optical rotation, namely the rotation of the polarization plane of transmitted light, is one of the representative phenomena in chiral materials. In contrast, ferroaxial materials allow $m_{\perp}$ symmetry while breaking $m_{\parallel}$ symmetry. Consequently, chirality-related phenomena such as optical rotation do not originate from ferroaxial order alone; rather, they are induced by applying an electric field {\bf E} perpendicular to the $m_{\perp}$ plane (and parallel to {\bf A}), which breaks the remaining $m_{\perp}$ symmetry. Thus, ferroaxial systems under {\bf E} along {\bf A} can be chiral. The linear electrogyration effect, introduced in Section 4.1, is essentially ascribed to this electric-field-induced chirality in ferroaxial materials. Beyond its utility for ferroaxial domain mapping, the electrogyration effect enables tunable optical rotation of incident light, offering technical advantages for light-polarization control devices. However, the magnitude of electrogyration reported in early studies targeting the visible light region was very small, with typical coefficients in ferroaxial materials ranging from $10^{-5}$ to $10^{-6}$ deg V$^{-1}$.\cite{Hayashida1,Yamagishi1,Kajita1,Hayashida2} Recently, however, the linear electrogyration effect in NiTiO$_3$ was reported to be strongly enhanced in the near-infrared region, where the photon energy corresponds to the Ni$^{2+}$ $d$$-$$d$ MD transition, particularly at low temperatures where phonon effects are suppressed (Figs. 9A-9C).\cite{Hayashida3} This enhancement is understood in terms of the interference between the ED and MD transitions. Consequently, the maximum electrogyration coefficient reaches approximately $8 \times 10^{-3}$ deg V$^{-1}$, nearly three orders of magnitude larger than that in the visible region. This result is expected to stimulate further research into electrogyration and its potential applications.

Another representative chirality-related phenomenon is magnetochiral dichroism (MChD), which manifests as an asymmetry in the absorption of two counter-propagating unpolarized electromagnetic waves in magnetized chiral materials. This absorption asymmetry depends on the sign of the system's chirality as well as the relative orientation between the magnetic field (or magnetization) and the wave propagation vector. A corresponding effect also emerges in ferroaxial systems under an applied electric field, termed electric-field-induced MChD (E-MChD). Hayashida {\it et al.} reported E-MChD in ferroaxial NiTiO$_3$.\cite{Hayashida4} They performed spectroscopic measurements of E-MChD by taking the difference of absorption coefficients obtained with and without electric and magnetic fields, observing distinct signals in the near-infrared region corresponding to the Ni$^{2+}$ $d$$-$$d$ MD transitions (Figs. 9D-9F). The E-MChD in magnetized ferroaxial materials enables electric control of light transmission. Such electric-field-induced chirality-related optical phenomena, including electrogyration and E-MChD, are expected to stimulate research on ferroaxial materials as platforms for electrically controlling optical properties. 

\subsection{Coexistence of ferroaxial order and other orders} 
As introduced in Section 1, early studies on ferroaxial order primarily focused on its role as the driving force behind spin-driven ferroelectricity in proper-screw systems such as Cu$_3$Nb$_2$O$_8$,\cite{Johnson1} RbFe(MoO$_4$)$_2$,\cite{Hearmon1} and CaMn$_7$O$_{12}$.\cite{Johnson2} In proper-screw spin systems exhibiting magnetic helicity $\sigma$, where spins rotate in a plane perpendicular to the propagation vector of the screw, the magnetic structure breaks all mirror symmetries. This renders the systems chiral rather than polar, thereby precluding ferroelectricity.\cite{Katsura1} However, when ferroaxial order is superimposed on the proper-screw spin structure, $\sigma$ can be coupled phenomenologically to the electric polarization {\bf P} and ferroaxial moment {\bf A} through a trilinear term, $\sigma{\bf A}\cdot{\bf P}$, which induces spin-driven ferroelectricity. In spin-driven ferroelectrics, the magnetic order itself lowers the system’s symmetry into one of the 31 ferroelectric magnetic point groups (Fig. 3). Analogously, when a magnetic order places the system into one of the 43 ferroaxial magnetic point groups (Fig. 3),\cite{Hayami1,Hayami2,Yang1} such systems can be categorized as spin-driven ferroaxial systems. 

This coexistence of ferroaxial order and screw spin order (i.e., chiral order), rendering the system ferroelectric, reflects the fundamental three-way relationship among axial, chiral, and polar states. The interplay among these three states forms a closed algebraic structure. Consequently, coupling any two of these states symmetrically mandates the emergence of the third (polar $\times$ chiral $\rightarrow$ axial, chiral $\times$ axial $\rightarrow$ polar, and axial $\times$ polar $\rightarrow$ chiral).\cite{Cheong2} Based on these symmetry relationships, structural transitions in several types of ferroic materials have been successfully elucidated. For example, a chiral structural transition ($4/mmmF422$) in Ba(TiO)Cu$_4$(PO$_4$)$_4$, which features polar structural units, is driven by their rotational (axial) distortions.\cite{Hayashida5} Similarly, a ferroelectric (polar) transition ($4/mmmF4mm$) in quasi-one-dimensional magnetic compounds Sr$M_2$V$_2$O$_8$ ($M =$ divalent metal such as Co), which contain chiral screw structural units, is induced by their rotational (axial) distortions.\cite{Nagai2} For Ni$_3$TeO$_6$, which belongs to the chiral-polar-ferroaxial point group $3$ (Section 2.2), the coupling and decoupling of polar, chiral, and ferroaxial orders were elucidated by combining circular birefringence measurements with ED-EQ SHG.\cite{Zhang1} 

The coexistence of ferroaxial and ferrotoroidic orders has also been discussed in several compounds belonging to ferroaxial point group, such as MnTiO$_3$,\cite{Sekine1} CoTe$_6$O$_{13}$,\cite{Xu1} and PbMn$_2$Ni$_6$Te$_3$O$_{18}$.\cite{Nakamura1,Aoyagi1} As seen in Fig. 3, eight magnetic point groups ($\bar{1}'$, $2'/m$, $2/m'$, $\bar{4}'$, $4/m'$, $\bar{3}' , \bar{6}'$, and $6/m'$) are simultaneously ferroaxial and ferrotoroidic, while being neither ferroelectric nor ferromagnetic. Consequently, in materials belonging to these magnetic point groups, therefore, ferroaxial and ferrotoroidic orders can coexist. MnTiO$_3$ crystallizes in the ilmenite structure with the point group  $\bar{3}$,  which is identical to that of ferroaxial NiTiO$_3$. A key feature of MnTiO$_3$ is its antiferromagnetic structure with the ferroaxial-ferrotoroidic magnetic point group $\bar{3}'$. Using SHG selection rules and spatial imaging techniques, ferroaxial and ferrotoroidic domains were spatially resolved, revealing no clear correlation between these two types of ferroic domains.\cite{Sekine1} CoTe$_6$O$_{13}$, which belongs to the ferroaxial point group $\bar{3}$, also exhibits antiferromagnetic order with the ferroaxial-ferrotoroidic magnetic point group $\bar{3}'$.\cite{Xu1} PbMn$_2$Ni$_6$Te$_3$O$_{18}$ crystallizes in a hexagonal structure with the ferroaxial point group $6/m$. It undergoes a ferrotoroidic (antiferromagnetic) phase transition at 86 K, yielding the ferroaxial and ferrotoroidic magnetic point group to $6/m'$. The emergence of ferrotoroidicity was interpreted in terms of a combination of ferroaxial-type structural rotation and falsely chiral antiferromagnetism.\cite{Nakamura1}

Furthermore, a triangular lattice antiferromagnet BaCoSiO$_4$ exhibits multiple ferroic orders.\cite{Xu2} At room temperature this compound crystallizes in a structure that is simultaneously ferroaxial, chiral, and polar (space group: $P6_3$, point group: $6$). Upon cooling, it exhibits an antiferromagnetic transition into a state with the magnetic point group $6$. This magnetic point group belongs to the eight magnetic point groups ($1$, $2$, $2'$, $m$, $m'$, $4$, $3$, and $6$) where all four primary types of ferroic orders with vector order parameters ({\bf A}, {\bf P}, {\bf M}, and {\bf T}) coexist (Fig. 3).

\begin{figure*}[t]
\begin{center}
\includegraphics[width=0.9\textwidth]{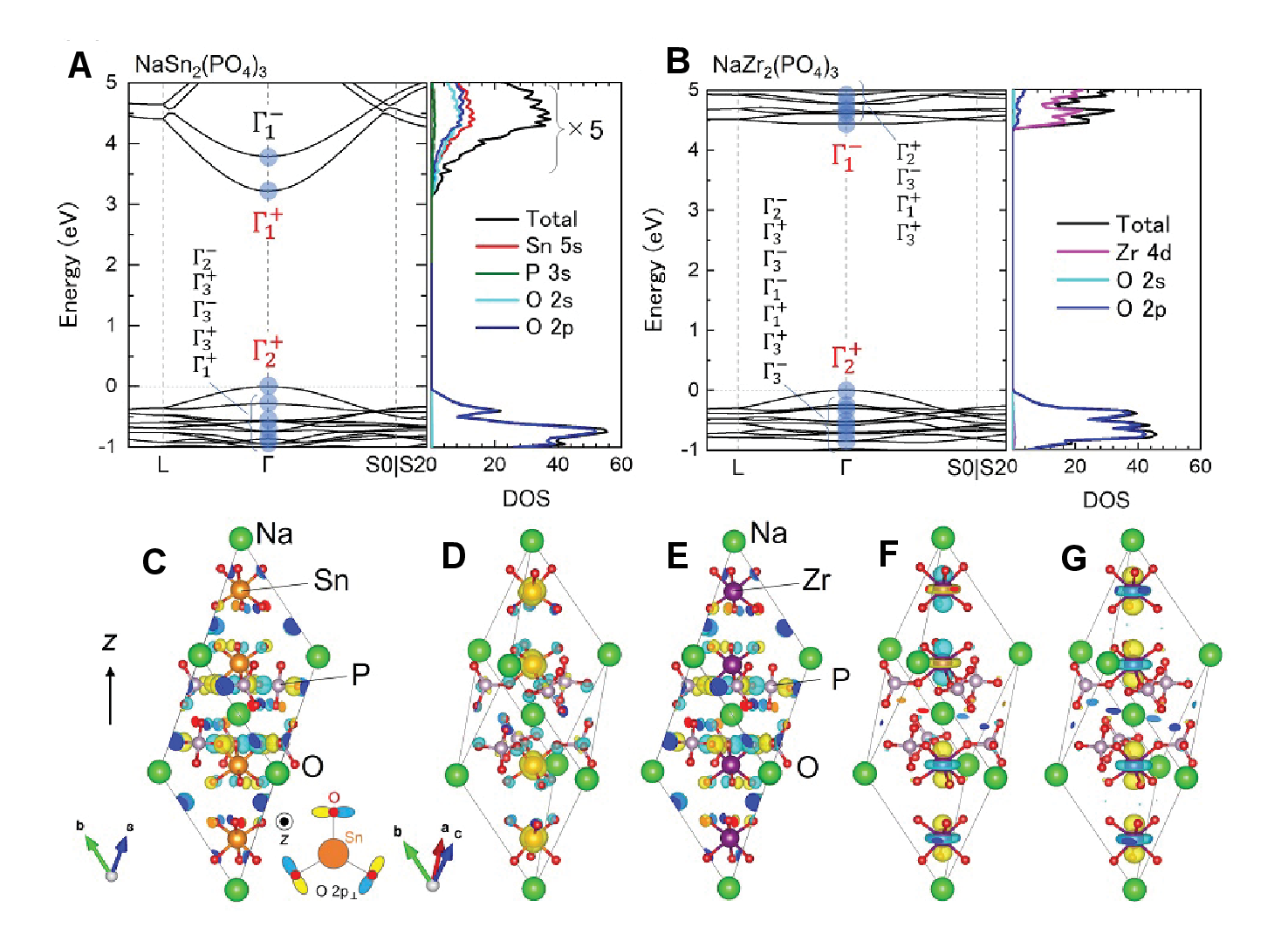}
\end{center}
\caption{Electronic band structures with the irreducible representations (irreps) and projected densities of states (DOSs) in the non-ferroaxial $R\bar{3}c$ phase of NaSn$_2$(PO$_4$)$_3$ (A) and NaZr$_2$(PO$_4$)$_3$ (B). Real parts of the wave functions in the $\Gamma_2^+$ VBM state (C) and the $\Gamma_1^+$ CBM state (D) of NaSn$_2$(PO$_4$)$_3$. Here VBM and CBM donate valence band maximum and conduction band minimum. Those in the $\Gamma_2^+$ VBM state (E), the $\Gamma_1^-$ CBM state (F), and the $\Gamma_1^+$ third CBM state (G) of NaZr$_2$(PO$_4$)$_3$. Yellow (sky blue) lobes denote positive (negative) phases of the wave functions. The schematic illustration of the inset in (C) represents the arrangement of O 2$p_\perp$ orbitals viewed along the $z$ direction ($\parallel$ hexagonal $c$ axis). Reprinted with permission from Ref. \citen{Nagai1}). Copyright 2023 American Chemical Society.}
\label{f10}
\end{figure*}

\section{Microscopic understanding of ferroaxial order}
In parallel with the experimental progress on ferroaxial order, its theoretical understanding has also advanced significantly in recent years. 
\subsection{Driving force of ferroaxial transition} 
The driving force of the ferroaxial phase transition in Na-superionic conductors, Na$M_2$(PO$_4$)$_3$ ($M =$ tetravalent metals), has been investigated using first-principles calculations and representation-theory analyses within the framework of the second-order Jahn–Teller (SOJT) effect.\cite{Nagai1} Experimentally, systems containing post-transition metals ($M =$ Ge and Sn) undergo a rotational distortion type ferroaxial transition ($\bar{3}mF\bar{3}$), whereas those with early transition metals ($M =$ Ti and Zr) maintain the non-ferroaxial $\bar{3}m$ structure.\cite{Rodrigo1} This structural dichotomy cannot be explained solely by chemical pressure ascribed to differences in ionic radii $r$ ($r_{\rm Zr} > r_{\rm Sn} > r_{\rm Ti} > r_{\rm Ge}$).\cite{Shannon1} Comparing the electronic band structures and projected densities of states (DOSs) in the high-symmetry non-ferroaxial phase provides key insights into this mechanism. Figures 10A and 10B show the electronic band structures labeled with irreducible representations (irreps) and DOSs in the high-symmetry phase of NaSn$_2$(PO$_4$)$_3$ and NaZr$_2$(PO$_4$)$_3$, respectively.\cite{Nagai1} For NaSn$_2$(PO$_4$)$_3$ (Figs. 10A and 10D), the conduction band minimum (CBM) primarily comprises Sn 5$s$ orbitals hybridized with O 2$s$ and P 3$s$ orbitals, transforming as the irrep $\Gamma_1^+$. The valence band maximum (VBM) is dominated by O 2$p_{\perp}$ orbitals perpendicular to the c axis, transforming as $\Gamma_2^+$ (Figs. 10A and 10C). Evaluating the direct product of these wave functions under the $\Gamma_2^+$ ferroaxial mode yields $\Gamma_2^+ \otimes \Gamma_2^+ \otimes \Gamma_1^+ = \Gamma_1^+$. Because this result contains the totally symmetric representation $\Gamma_1^+$, mixing between the CBM and VBM is symmetry-allowed, stabilizing the $\Gamma_2^+$ ferroaxial mode and driving the phase transition via the SOJT effect.

Conversely, NaZr$_2$(PO$_4$)$_3$ exhibits a markedly different CBM composed primarily of Zr 4$d_{z^2}$ orbitals (Fig. 10B). Due to a $++- -$ phase arrangement along the $c$ axis (Fig. 10F), the CBM forms an odd-parity state transforming as $\Gamma_1^-$. Although its VBM retains $\Gamma_2^+$ symmetry similar to that of NaSn$_2$(PO$_4$)$_3$, evaluating the direct product yields $\Gamma_2^+ \otimes \Gamma_2^+ \otimes \Gamma_1^- = \Gamma_1^-$. The absence of the totally symmetric representation indicates that hybridization between the CBM and VBM is symmetry-forbidden under ferroaxial distortion. Consequently, the ferroaxial mode is energetically unfavorable in NaZr$_2$(PO$_4$)$_3$ due to the lack of significant SOJT interactions. Thus, rotational distortion type ferroaxial phase transitions in Na$M_2$(PO$_4$)$_3$ systems occur only when the electronic structures symmetrically permit CBM–VBM mixing. Such an SOJT-based analysis has also explained the difference between ferroaxial Na$_2$Hf(BO$_3$)$_2$ and non-ferroaxial K$_2$Hf(BO$_3$)$_2$.\cite{Nagai3} The SOJT effect lowers the system's total energy through structural distortion and chemical bond formation,\cite{Bersuker1} establishing itself as a principal origin of ferroaxial transitions in crystalline materials.

\subsection{Microscopic order parameter} 
As briefly introduced in Section 2.1, the electric toroidal dipole moment, represented by the vector product of the position vector ${\bf r}_i$ and the electric dipole ${\bf p}_i$ (Fig. 2B), is widely used to characterize the ferroaxial moment. However, this classical definition applies only to cluster 
s where ${\bf r}_i$ and ${\bf p}_i$ are treated as independent vectors. More recently, an atomic-scale description of the electric toroidal dipole has been introduced within the multipole expansion framework.\cite{Hayami4} In this scheme, it is defined by the vector product of two time-reversal-odd vectors, ${\bf G} \propto{\bf l} \times {\bf s}$, where {\bf l}  and s represent the orbital and spin angular momenta, respectively.\cite{Hayami1,Kusunose1} Since the natural conjugate field of {\bf G} is the rotational displacement field of the crystal lattice ${\bf {\nabla}} \times {\bf u}$, where {\bf u} is a displacement field, {\bf G} is not directly coupled to uniform electromagnetic fields. Instead, {\bf G}  acts as a rotator in electromagnetic responses, giving rise to transverse (or rotational, off-diagonal) transport, magnetic, and optical responses (Section 5.1). Under such conditions, for example, an applied magnetic field {\bf B}  induces a transverse component of magnetization (${\bf m }\perp {\bf B}$), as both {\bf l} and {\bf s} couple to {\bf B}. 

 Bhowal and Spaldin studied the role of electric toroidal dipoles in order-disorder type ferroaxial NiTiO$_3$ and rotational distortion type K$_2$Zr(PO$_4$)$_2$, using first-principles electronic structure calculations.\cite{Bhowal1} They computed the evolution of the local electric toroidal dipole moments across the ferroaxial transitions, from the perspective of both the classical description, ${\bf A} \propto \sum_{i} {\bf r}_{i} \times {\bf p}_{i}$, and the atomic-scale description, ${\bf G} \propto{\bf l} \times {\bf s}$. They confirmed that the electric toroidal dipole acts as the order parameter for these ferroaxial transitions and highlighted the importance of relativistic spin-orbit coupling (SOC) in generating a nonzero atomic-site electric toroidal dipole moment. They also found that the ferroaxial phases of NiTiO$_3$ and K$_2$Zr(PO$_4$)$_2$ contain inversion-symmetry-broken subunits that generate vortices of local electric dipole moments. In addition to producing the net electric toroidal dipole moment, these vortices induce a hidden spin polarization in the band structure.

On the other hand, Xie {\it et al.} examined how ferroaxial-related electronic degrees of freedom evolve as a function of rotational distortion in K$_2$Zr(PO$_4$)$_2$ by employing density functional theory calculations combined with a symmetry-adapted closest Wannier method.\cite{Xie1} Consequently, they revealed that the electronic origin of the ferroaxial transition in K$_2$Zr(PO$_4$)$_2$ arises predominantly from spin-independent orbital hybridizations among different orbitals and atoms, with relativistic SOC having only a negligible influence. Furthermore, within a complete multipole operator basis set, they demonstrated that various multipolar degrees of freedom—not only the electric toroidal dipole but also the electric toroidal octupole and electric hexadecapole—emerge as multisite spinless bases that significantly affect the electronic structure, thereby serving as quantitative order parameters for the electronic aspect of ferroaxiality. 

Reexamining physical quantities from the perspective of relativistic quantum mechanics, Hoshino {\it et al.} introduced electron chirality as a framework for quantifying symmetry breaking in chiral and ferroaxial materials.\cite{Hoshino1,Miki1,Hoshino2} The chiral state, or ``handedness'', of an electron, is described as the projection of its spin along its momentum direction. They formulated the chirality density, a position-dependent quantity representing the difference between right- and left-chiral contributions to the charge density. Furthermore, the axiality density was introduced as the difference between right- and left-chiral contributions to the electric polarization. Using this framework, first-principles calculations were performed for chiral tellurium and ferroaxial K$_2$Zr(PO$_4$)$_2$, revealing characteristic spatial distributions of electron chirality within the unit cell that directly reflect the underlying chiral and axial lattice symmetries. Moreover, the energy dependence of the spatially averaged electron chirality, which corresponds to the chiral asymmetry in the electron density of states, was computed. 

\section{Conclusion}
This review summarizes recent advances in research on ferroaxial order, which is characterized by an axial vector invariant under both time reversal and space inversion. Due to this featureless symmetry, ferroaxial order has long been overlooked as a distinct type of ferroic order, despite breaking mirror symmetry with respect to a plane parallel to the principal axis. For a state to be classified as a true ferroic order, it must generally possess the following defining characteristics: a phase transition from a high-symmetry non-ferroic phase to a low-symmetry ferroic phase, the formation of domains with opposite signs of the order parameter, and the switching of these domains by a conjugate field. As introduced in this review, recent extensive studies have experimentally demonstrated all of these characteristics for ferroaxial order. Consequently, ferroaxial order satisfies the definition of a ferroic order and can be recognized as a true ferroic order, in the same manner as ferroelastic, ferroelectric, ferromagnetic, and ferrotoroidic orders. 

Regarding materials, this review focuses primarily on ferroic crystals with at least trigonal symmetry, excluding triclinic and monoclinic ferroaxial structures of low symmetry in which all the point groups ($1$, $\bar{1}$, $2$, $m$, and $2/m$) are ferroaxial. When including materials with these low-symmetry systems, a considerable number of crystalline materials exhibit ferroaxiality (according to a survey of 280,000 inorganic and organic compounds, more than 50\% belong to these low-symmetry point groups\cite{Newnham2}). These low-symmetry systems often display concurrent ferroic orders, such as ferroelastic and/or ferroelectric order, giving rise to complex, coexisting domain states that make probing the pure ferroaxial nature challenging. Nevertheless, couplings among the coexisting orders and the manipulation of ferroaxial order by a non-conjugate field can be expected. Furthermore, within the framework of magnetic symmetry introduced in Section 2.2, a wider variety of magnetism-related couplings, such as ferromagnetic and ferrotoroidic orders, are anticipated. Section 5.3 introduces several examples of the coexistence of ferroaxial order and other ferroic orders. However, the mutual manipulation of other ferroic orders via the switching of ferroaxial order parameter remains challenging at the present stage. 

Finally, let me conclude with a brief outlook on future research into ferroaxial order. One of the major challenges remaining in this field is domain control. Although the switching of ferroaxial domains using electric fields or terahertz light pulses has been demonstrated, as noted in Section 4.2, this capability has not yet been utilized to investigate the physical properties and functionalities unique to ferroaxial materials. In other words, reliable and deterministic domain control has yet to be firmly established. This difficulty stems largely from the lack of easily accessible conjugate external fields and suitable host materials. From the perspective of materials exploration, high-throughput screening of large-scale databases based on symmetry criteria has been proposed to efficiently identify candidate compounds undergoing ferroaxial phase transitions.\cite{Yamagishi1} Looking ahead, the integration of database screening and artificial intelligence is expected to further accelerate the search for novel ferroaxial materials. Meanwhile, in terms of exploring physical properties, numerous theoretical proposals predicting phenomena unique to ferroaxial order, such as those highlighted in this article, have emerged in recent years and likewise await experimental vertification. Although ferroaxial order still leaves many avenues unexplored, I hope this article sparks broader interest in ferroaxial materials and stimulates further breakthroughs in elucidating their underlying mechanisms and discovering new compounds and functionalities.

\section*{Acknowledgments}
The author thanks Dr. Takeshi Hayashida and Dr. Takayuki Nagai for their help in editing the manuscript. The illustrations of the crystal structures were drawn using the software VESTA.\cite{Momma1} Some of the work presented here was supported in part by KAKENHI (Grant Numbers JP25H01247 and JP25H00392).

\end{document}